\documentclass[aip,pof,reprint,twocolumn,floatfix,amsmath,amssymb]{revtex4-2}

\usepackage[T1]{fontenc}
\usepackage{lmodern}
\usepackage{microtype}
\usepackage[letterpaper,textwidth=7in,textheight=9.25in,centering,columnsep=0.24in]{geometry}
\usepackage{graphicx}
\usepackage{dcolumn}
\usepackage{bm}
\usepackage{booktabs}
\usepackage{multirow}
\usepackage{array}
\usepackage{xcolor}
\usepackage[colorlinks=true,linkcolor=blue,citecolor=blue,urlcolor=blue]{hyperref}

\newcommand{\bu}{\bm{u}}
\newcommand{\bx}{\bm{x}}
\newcommand{\by}{\bm{y}}
\newcommand{\bv}{\bm{v}}
\newcommand{\bA}{\bm{A}}
\newcommand{\bH}{\mathcal{H}}
\newcommand{\bR}{\mathbb{R}}

\begin{document}

\title{UniTurbFlow: A local flow matching model for reconstructing three-dimensional incompressible turbulence from sparse velocity measurements}

\author{Mingjin Lou}
\email{ml1325@ic.ac.uk}
\affiliation{Faculty of Engineering, Imperial College London, London SW7 2AZ, United Kingdom}

\author{Ze Dong}
\email{DONG0177@e.ntu.edu.sg}
\affiliation{Nanyang Technological University, Singapore}

\begin{abstract}
Reconstructing turbulent flows from sparse velocity measurements requires knowledge of how flow structures are distributed in space and how motion is organized across scales. However, accurately locating regions of intense rotation does not necessarily imply that the fine-scale motion within them has been recovered. To investigate this distinction, we introduce \textsc{UniTurbFlow}, a local flow matching framework for three-dimensional turbulent flow reconstruction from sparse observations at a single instant. The model learns a velocity drift from $32^3$ patches of isotropic turbulence through the discrete curl of a neural vector potential. A biharmonic correction incorporates the available measurements during reconstruction. Across three $128^3$ subvolumes, introducing the learned drift increased the spatial overlap of high-$Q$ regions from 0.3585 to 0.4172 at equal volume, despite larger errors at the measurement locations and in the energy spectrum. On a separate subvolume, the ensemble mean of eight conditional realizations matched 19 of 109 elongated high-$Q$ regions at the reference threshold. Within these matched regions, the normalized inner product between the reconstructed and reference curls of windowed velocity decreased from 0.83 in Fourier shells 17--32 to 0.08 in shells 49--58. These findings reveal a separation between the spatial localization of rotation-dominated structures and the recovery of their internal motion at fine scales.
\end{abstract}

\maketitle
\twocolumngrid

\section{Introduction}
\label{sec:intro}

Consider two probes that measure the transverse velocity $u_y$ at points separated along $x$. Dividing the difference between their readings by the probe spacing gives the average of $\partial u_y/\partial x$ along the line joining them. A nearly uniform gradient and a sharp change confined to a short segment can give the same average. This derivative contributes to both rotation and strain, whose local values are consequently difficult to infer from sparse velocity measurements.~\cite{raffel2018piv,zaki2021from} We use local flow matching to study how accurately a reconstruction from a single sparse velocity snapshot locates regions where rotation dominates strain. We then examine the motion recovered within those same regions at different scales.

Reconstruction methods differ in the assumptions they make about the flow between probes. Gappy proper orthogonal decomposition represents the field as a linear combination of modes learned from training data.~\cite{buithanh2004aerodynamic,venturi2004gappy} Neural networks can learn a nonlinear mapping from sparse observations to velocities on a grid or at individual query points.~\cite{fukami2021voronoi,santos2023senseiver} A network can also enforce incompressibility by predicting the coefficients of divergence-free kernels from three-dimensional samples.~\cite{idoughi2026dfk} The resulting velocity gradient has zero trace, but this constraint alone leaves the local balance between rotation and strain undetermined.

Generative models allow several reconstructions of the same measurements. Conditional diffusion has been applied to spatiotemporal turbulence data, sparsely sampled velocity fields and turbulent wakes.~\cite{du2024confild,amoros2026guiding,oommen2026learning} Given observations over time, Cleary and Zaki~\cite{cleary2026nonunique} constrained candidate initial states by requiring their Navier--Stokes evolution to agree with the observations. A single snapshot supplies no such temporal constraint. When small eddies appear at slightly different positions across realizations, averaging the velocities can attenuate these eddies even as it reduces the mean squared velocity error.

The effect of a displacement depends on scale. Translating a periodic velocity field leaves its energy spectrum unchanged. A Fourier mode changes sign under a shift of half a wavelength along its wavevector. The same displacement barely changes the phase of a much longer wave. Comparisons of energy spectra~\cite{tricard2026flowreconbench} can therefore miss errors in the positions of small eddies. Maps of vorticity magnitude help locate intense rotation.~\cite{kong2026highfidelity} Even when two such maps agree on the location of a structure, the fine-scale vorticity vectors within it can point in different directions.

\begin{figure*}[!t]
    \centering
    \includegraphics[width=\textwidth]{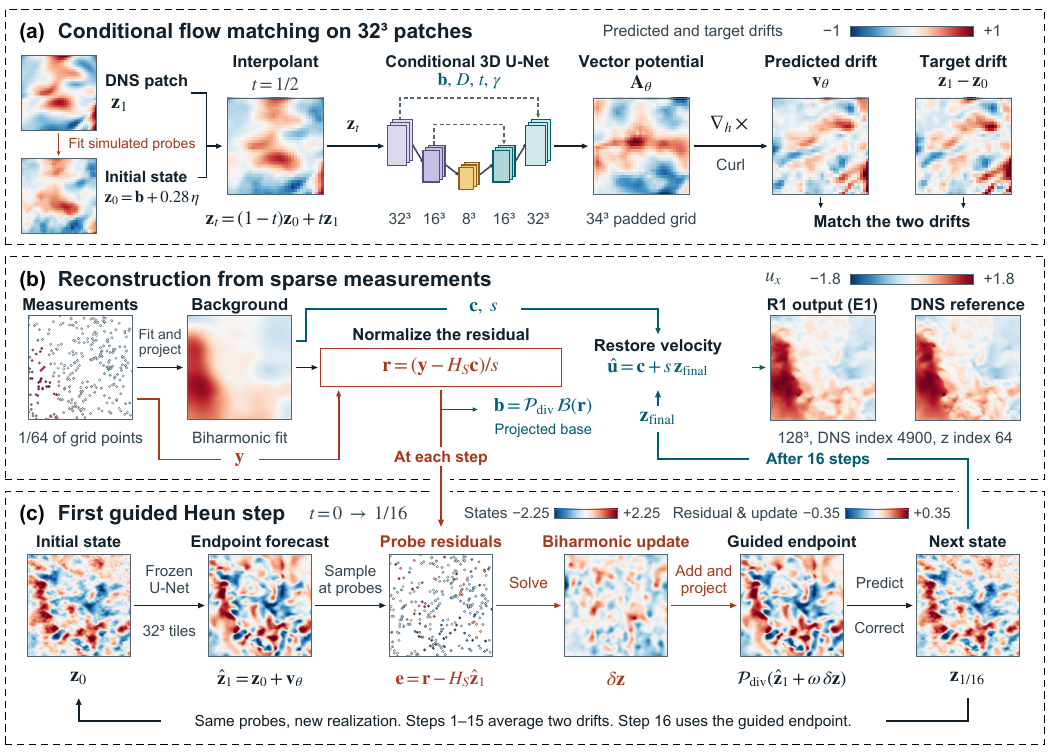}
    \caption{\label{fig:framework}Conditional flow matching and reconstruction (R1). Colors show the first vector component. (a) Adding curl noise to the projected fit $\mathbf b$ of simulated measurements gives $\mathbf z_0$. At $t=1/2$ the U-Net predicts a $34^3$ potential whose curl approximates $\mathbf z_1-\mathbf z_0$ on a $32^3$ patch (DNS index 100, local $z$ index 16). Color limits are $\pm1.5$ for the states and $\pm2$ for the potential. (b) E1 is the first reconstruction from 32\,768 noiseless probes. (c) A separate realization uses the same probes. The first Heun step averages the guided drifts at the initial and predicted states. Panels (b) and (c) show the same $xy$ plane (DNS index 4900, zero-based $z$ index 64).}
\end{figure*}

We develop \textsc{UniTurbFlow} to examine this distinction in three-dimensional turbulence. Flow matching can incorporate measurement operators and projection during reconstruction.~\cite{wang2026mofm} Training on local patches also allows reconstruction over larger domains, as demonstrated for wall pressure.~\cite{parikh2026patched} Motivated by Kolmogorov's local similarity hypothesis,~\cite{kolmogorov1941local} we train on normalized $32^3$ patches of isotropic turbulence. A network predicts a vector potential whose discrete curl defines the local drift. We combine predictions from overlapping patches and correct the predicted velocity by biharmonic interpolation of the probe residuals followed by projection.

We identify regions where rotation dominates strain by large positive values of the second invariant $Q$ of the velocity gradient.~\cite{hunt1988eddies} To test where the largest values occur, we select equal volumes in the reconstruction and the direct numerical simulation (DNS). We switch the learned drift on and off while keeping the measurements and all other reconstruction steps fixed. On each of three $128^3$ subvolumes, the drift increases the overlap of the selected regions despite a larger velocity error at the probes.

On a separate subvolume, we use a conditional bridge in which the measurements also determine the initial estimate and condition the drift (Fig.~\ref{fig:framework}). We compare individual realizations with ensemble means, averaging velocity before computing $Q$. In addition to matching volumes, we apply the same DNS threshold to both fields to test whether the reconstructed values reach the reference level. We then compare the curls of the windowed velocity fields within elongated high-$Q$ regions across successive Fourier bands. In a post hoc analysis, we hold fixed the 19 DNS regions matched by the mean of the first eight realizations at the common threshold. Within these regions, the pooled normalized inner product of the reconstructed and reference curls falls from 0.83 in Fourier shells 17--32 to 0.08 in shells 49--58.

\section{Methodology}
\label{sec:method}

We first describe the local prior and its Euler sampler, used for the prototype and the larger unconditional model. Section~\ref{sec:bridge} describes the changes for the conditional bridge. In both formulations $t$ denotes flow matching time within a single snapshot.

\subsection{Observation model and working grid}
\label{sec:problem}

Consider an incompressible 3D turbulent velocity field $\bu: \Omega \subset \bR^3 \to \bR^3$ satisfying $\nabla \cdot \bu = 0$ on a Cartesian or stretched rectilinear domain $\Omega = [x_{\min}, x_{\max}] \times [y_{\min}, y_{\max}] \times [z_{\min}, z_{\max}]$. We observe velocity vectors at $M$ arbitrary 3D physical coordinates $\{\bx_m\}_{m=1}^M \subset \Omega$,
\begin{equation}
    \by_m = \bu(\bx_m) + \bm{\epsilon}_m, \quad \bm{\epsilon}_m \sim \mathcal{N}(\bm{0}, \sigma_{\mathrm{obs}}^2 \bm{I}_3),
    \label{eq:obs_model}
\end{equation}
where $\sigma_{\rm obs}$ is the noise standard deviation per component. For the synthetic test observations we set the noise level relative to the DNS fluctuation RMS over the entire subvolume,
\begin{equation}
 (u'_{\rm DNS})^2=\frac{1}{3N}\sum_{i=1}^N
 \|\bu_i-\langle\bu\rangle_{\rm DNS}\|_2^2 .
\end{equation}
Here $N$ counts all grid points and the mean is taken separately for each velocity component. We supply the resulting $\sigma_{\rm obs}$ to the reconstruction procedure. The sensor locations may correspond to random 3D point probes, Lagrangian particle tracks, or planar slices such as orthogonal 2D PIV sheets.

Wall-bounded DNS and experimental volumes frequently have anisotropic grid spacings $(\Delta x, \Delta y, \Delta z)$, such as Chebyshev clustering along the wall-normal coordinate in channel flow. Applying a 3D convolutional prior trained on isotropic grids directly in index space stretches eddies along the finer coordinate axes and distorts discrete curl and divergence stencils. We therefore construct an isotropic physical working grid $\mathcal{G}_h$ with uniform spacing
\begin{equation}
    h = \max\!\left(\Delta x_{\mathrm{med}},\, \Delta y_{\mathrm{med}},\, \Delta z_{\mathrm{med}}\right),
    \label{eq:iso_spacing}
\end{equation}
where $\Delta \xi_{\mathrm{med}}$ denotes the median native spacing along axis $\xi \in \{x,y,z\}$. We use the largest of these spacings to avoid upsampling the coarsest axis according to this criterion. The trilinear observation operator evaluates the field at the physical sensor coordinates $\bx_m$ (Sec.~\ref{sec:guidance}). For the stretched channel grid, we construct the working cube by resampling the finer axes where needed. If the requested output coordinates differ from the working grid, we use trilinear interpolation to return the reconstruction to those coordinates.

\subsection{A local flow matching prior with a discrete curl}
\label{sec:prior}

\subsubsection{Linear interpolation between solenoidal fields}

Let $\bx_1 \in \bR^{3 \times P \times P \times P}$ be a normalized turbulent velocity patch of size $P^3$ from a projected source volume, with $P=32$. We draw $\bx_0 \in \bR^{3 \times P \times P \times P}$ from an isotropic solenoidal base distribution $p_0$. With independently sampled endpoints,\cite{lipman2023flow,liu2023rectified} we define the interpolant
\begin{equation}
    \bx_t = (1 - t)\,\bx_0 + t\,\bx_1, \qquad t \in [0, 1],
    \label{eq:ot_path}
\end{equation}
whose conditional target velocity is constant along each path: $\bv^*(\bx_t, t \mid \bx_0, \bx_1) = \bx_1 - \bx_0$. Because the discrete divergence operator $D_h$ is linear, if both $\bx_0$ and $\bx_1$ satisfy $D_h \bx_0 = \bm{0}$ and $D_h \bx_1 = \bm{0}$, then every intermediate state $\bx_t$ and the exact target velocity $\bx_1 - \bx_0$ lie in the solenoidal subspace $\ker(D_h)$.

For a $P^3$ patch, we draw independent standard Gaussian vector potential components on a periodic grid with $B=P+16+2=50$ nodes per side. We remove the zero Fourier mode. For integer mode vectors $\bm{k}\ne\bm{0}$ we use the filter
\begin{equation}
    W(\bm{k}) \propto \big(|\tilde{\bm{k}}|^2 + \epsilon\big)^{-1/2}\,\big(1 + |\bm{k}|^2 / k_c^2\big)^{-\alpha/2},
    \label{eq:prior_filter}
\end{equation}
where $\tilde{k}_i=\sin(2\pi k_i/B)$ is the modified wavenumber of the centered difference in grid units. We use $\epsilon=10^{-4}$, $\alpha=0.5$ and $k_c=4$. After the inverse transform we retain the central $34^3$ potential and take its centered curl to obtain a $32^3$ velocity. We divide by a single root-mean-square (RMS) amplitude over all nodes and all three components. This scaling preserves zero interior divergence in exact arithmetic. For larger reconstruction grids we extend each axis by the same 18 nodes before filtering and cropping.

\subsubsection{Parameterization through a discrete curl}

We use the U-Net architecture\cite{ronneberger2015unet} to predict a vector potential. On a uniform cubic patch, we measure discrete incompressibility through second-order central differences at the interior points $[1,P-2]^3$,
\begin{equation}
\begin{aligned}
    (D_h \bv)_{i,j,k} &= \frac{v^x_{i+1,j,k} - v^x_{i-1,j,k}}{2h} + \frac{v^y_{i,j+1,k} - v^y_{i,j-1,k}}{2h} \\
    &\quad + \frac{v^z_{i,j,k+1} - v^z_{i,j,k-1}}{2h} = 0,
\end{aligned}
\label{eq:div_central}
\end{equation}
We obtain the local drift by taking the discrete curl of a vector potential $\bA_\theta$ on a grid of size $(P+2)^3$, with one extra cell on each face. We use grid units ($h=1$) in the network.
\begin{equation}
    \bv_\theta(\bx_t, t) = \nabla_h \times \bA_\theta(\bx_t, t).
    \label{eq:curl_head}
\end{equation}
With the same centered stencils, the mixed differences cancel and $D_h(\nabla_h \times \bA)\equiv 0$ at interior points in exact arithmetic. In a numerical test with random vector potentials, the maximum absolute divergence divided by the velocity standard deviation over $h$ was $5.15\times10^{-7}$ in \texttt{float32} and $8.21\times10^{-16}$ in \texttt{float64}. The resulting probability flow satisfies
\begin{equation}
    \frac{d\bx_t}{dt} = \bv_\theta(\bx_t, t)
    \label{eq:ode}
\end{equation}
which preserves the interior divergence constraint in exact arithmetic if the initial field is in $\ker(D_h)$.

Our prototype backbone \textsc{CurlUNet3D} is a 3D residual U-Net with base channel width $C_0 = 48$, channel multipliers $(1, 2, 4)$ across three resolution stages ($32^3, 16^3, 8^3$), adaptive group normalization (AdaGN) conditioned on sinusoidal embeddings of $t$, and multihead self-attention based on scaled dot products at the $8^3$ bottleneck (17.11M parameters in total). We replicate the outermost decoder features by one cell on each face. Two $3^3$ convolutions separated by a SiLU activation map the padded features to $\bA_\theta$ on the $34^3$ grid. Its centered curl gives the drift in Eq.~(\ref{eq:curl_head}).

For compatible centered differences, adding a discrete gradient $\nabla_h\psi$ to $\bA$ leaves $\nabla_h\times\bA$ unchanged. We penalize the potential amplitude with weight $\lambda_g=10^{-5}$. Let $\langle\cdot\rangle_n$ denote the arithmetic mean over all three components and all $n^3$ grid points, with squaring applied componentwise. The drift error and potential are thus averaged on their respective grids.
\begin{equation}
\begin{aligned}
    \mathcal L(\theta) = \mathbb E_{t,\bx_0,\bx_1}\Big[&
    \big\langle\big(\bv_\theta(\bx_t,t)-(\bx_1-\bx_0)\big)^2\big\rangle_{32} \\
    &+\lambda_g\big\langle\bA_\theta(\bx_t,t)^2\big\rangle_{34}\Big].
\end{aligned}
\label{eq:fm_loss}
\end{equation}
Following Esser \textit{et al.},\cite{esser2024scaling} we sample $t$ from a logit-normal distribution, $t = \mathrm{sigmoid}(z)$ with $z \sim \mathcal{N}(0, 1)$, which concentrates training samples at intermediate values of the flow matching time.

\subsubsection{Training across scales and cube symmetries}

The prototype and the larger unconditional prior use $32^3$ training patches. The range of physical scales depends on the size and spacing of the source volumes.
\begin{enumerate}
    \item \textit{Sampling and projection.} The $32^3$ prototype sources admit only unit stride. The larger $128^3$ sources together support effective strides of 1, 2 and 4 relative to the native DNS grid. At each admissible stride we subsample the source and apply the nonperiodic Helmholtz projection to the entire resulting volume before cropping. We sample a stride, a source from the corresponding pool and a $32^3$ patch within that source.
    \item \textit{Detrending and normalization.} We fit and subtract a linear trend $\bu_{\mathrm{lin}}(\bx)=\bm{a}_0+\bm{G}(\bx-\bar{\bx})$ with $\mathrm{tr}(\bm{G})=0$ on the cropped patch. We divide the residual by its RMS over the three components and all patch nodes before augmentation.
    \item \textit{Octahedral group augmentation.} The group $O_h$ contains the 48 signed axis permutations of a cube. For $R_g\in O_h$, the actions on velocity and vector potential are
    \begin{equation*}
    \begin{aligned}
        (\mathcal{T}_g\bu)(\bx) &= R_g\bu(R_g^\top\bx),\\
        (\mathcal{T}^{\mathrm{ax}}_g\bA)(\bx)
            &= \det(R_g)R_g\bA(R_g^\top\bx).
    \end{aligned}
    \end{equation*}
    We draw one group element at random for each training patch. We verified that the discrete curl commutes with the corresponding actions for all 48 elements. The U-Net uses standard convolutions and receives the symmetries through data augmentation.
\end{enumerate}

\subsection{Background separation and biharmonic guidance}
\label{sec:guidance}

At inference, we recover velocity on a working grid $\mathcal{G}_h$ of shape $(n_x,n_y,n_z)$ from $\{(\bx_m,\by_m)\}_{m=1}^M$. Overlapping tiles allow the same prior to process grids larger than the training patches.

\begin{table}[!tbp]
\caption{\label{tab:algorithm}Euler reconstruction with the unconditional \textsc{UniTurbFlow} prior. The measurement correction requires no backpropagation through the network.}
\begin{ruledtabular}
\begin{tabular}{>{\raggedright\arraybackslash}p{0.94\columnwidth}}
\textbf{Input:} Sparse observations $\{(\bx_m, \by_m)\}_{m=1}^M$, noise level $\sigma_{\mathrm{obs}}$, target domain $\Omega$, trained $32^3$ prior $\bv_\theta$, steps $K = 16$. \\
\textbf{1. Canonicalize:} Build isotropic grid $\mathcal{G}_h$ with $h = \max(\Delta x_{\mathrm{med}}, \Delta y_{\mathrm{med}}, \Delta z_{\mathrm{med}})$ and exact trilinear pair $(\bH, \bH^\top)$. \\
\textbf{2. Background separation:} Estimate solenoidal $\bu_{\mathrm{coarse}}$ via traceless linear trend ($\max n_\xi \le 32$) or biharmonic smoothing (\ref{eq:coarse_bg}) ($\max n_\xi > 32$); compute normalized residuals $\by_{\mathrm{norm}}$ and scale $u_{\mathrm{rms}}$. \\
\textbf{3. Solenoidal initialization:} Sample $\bx_0 \sim p_0$ via oversized spectral filter and exact discrete curl on $\mathcal{G}_h$. \\
\textbf{4. For} $k = 0, \dots, K-1$ with $t_k = k/K$, $t_{k+1} = (k+1)/K$: \\
\quad (a) Evaluate tiled $\bv_k = \bv_\theta(\bx_{t_k}, t_k)$ using overlapping $32^3$ tiles blended with a 3D Hann window and variance calibrated to $t_k$ (\ref{eq:expected_var}). \\
\quad (b) Forecast the normalized endpoint $\hat{\bx}_1^{(k)} = \bx_{t_k} + (1 - t_k)\bv_k$. \\
\quad (c) Compute residual $\bm{e}_k = \by_{\mathrm{norm}} - \bH(\hat{\bx}_1^{(k)})$ and $\tau_k = \sigma_{\mathrm{norm}}^2 + \gamma_0(1 - t_k)^2$. \\
\quad (d) Solve 3D biharmonic update $\delta\bx_1$ via exact dense spline ($M \le 3500$) or DCT-PCG (\ref{eq:biharmonic_pcg}) ($M > 3500$). \\
\quad (e) Guide $\tilde{\bx}_1^{(k)} = \hat{\bx}_1^{(k)} + (0.35 + 0.65\,t_{k+1})\,\delta\bx_1$. If $k=K-1$, apply the separable smoothing filter $[0.06,0.88,0.06]$. \\
\quad (f) Apply the algebraic Helmholtz projection $\bx_1^{(k)} = \mathcal{P}_{\mathrm{div}}(\tilde{\bx}_1^{(k)})$ via (\ref{eq:exact_helmholtz}). \\
\quad (g) Advance $\bx_{t_{k+1}}$ via (\ref{eq:ode_step}) (or set $\bx_1 = \bx_1^{(K-1)}$ at $k = K-1$). \\
\textbf{5. Output:} Return $\hat{\bu} = \bu_{\mathrm{coarse}} + u_{\mathrm{rms}}\,\bx_1$ mapped back to native coordinates.
\end{tabular}
\end{ruledtabular}
\end{table}

\subsubsection{Smooth solenoidal coarse background from sparse observations}

Large domains (such as $48^3$ or $128^3$) and wall-bounded flows contain eddies at the integral scale and curved mean velocity profiles (such as the logarithmic layer $U(y)$ in channel flow) that span scales wider than a single $32^3$ patch. Fitting a single global linear plane cannot remove curved shear or eddies larger than a single patch. Instead, we decompose the target velocity as
\begin{equation}
    \bu(\bx) = \bu_{\mathrm{coarse}}(\bx) + u_{\mathrm{rms}}\,\bx_1(\bx),
    \label{eq:coarse_fine}
\end{equation}
where $\bu_{\mathrm{coarse}}$ is estimated solely from the sparse observations. For cubes no larger than one patch ($\max(n_x, n_y, n_z) \le P$), we fit the exact traceless linear trend $\bu_{\mathrm{lin}}$ directly from $\{(\bx_m, \by_m)\}$ to match training canonicalization. For larger domains ($\max(n_x, n_y, n_z) > P$), we solve a smooth 3D biharmonic variational problem,
\begin{equation}
    \left(\bH^\top \bH + \alpha_c (-\Delta_{\mathrm{N}})^2\right) \tilde{\bu}_{\mathrm{coarse}} = \bH^\top \by,
    \label{eq:coarse_bg}
\end{equation}
where $-\Delta_{\mathrm N}$ is the negative Neumann Laplacian in grid units. For $N=n_x n_y n_z$ nodes, let $\bar{\rho}=M/N$ and $d_g=(N/M)^{1/3}$. We use a physical cutoff length $L_c=16h$ and set
\begin{equation}
    \begin{aligned}
    \alpha_{\rm geom} &= \max(\bar{\rho},10^{-4})\left(\frac{L_c}{\pi h}\right)^4,\\
    \alpha_c &= \max\!\left(\alpha_{\rm geom},\,
        \frac{4\sigma_{\rm obs}^2\,d_g^{3/2}}{\max(V_y,10^{-12})}\right),
    \end{aligned}
    \label{eq:alpha_coarse}
\end{equation}
where $V_y$ is the pooled sample variance after subtracting the mean of each measured component. We solve Eq.~(\ref{eq:coarse_bg}) by preconditioned conjugate gradients (PCG) with relative tolerance $10^{-4}$ and at most 45 iterations. We project the result to obtain $\bu_{\rm coarse}=\mathcal P_{\rm div}(\tilde{\bu}_{\rm coarse})$. For either background fit we form the probe residuals $\bm r_m=\by_m-(\bH\bu_{\rm coarse})_m$ and the noise-corrected scale
\begin{equation}
    u_{\rm rms}^2 = \max\!\left(
      \frac{\overline{\|\bm r_m\|_2^2}}{3}-\sigma_{\rm obs}^2,\,
      (0.20\,\sigma_{\by})^2,\,10^{-8}\right),
    \label{eq:u_rms}
\end{equation}
where the overbar averages over sensors and $\sigma_{\by}^2=\overline{\|\by_m-\bar{\by}\|_2^2}/3$. The inference scale $u_{\rm rms}$ depends on the probe residuals after background subtraction, the supplied noise variance and the two lower bounds in Eq.~(\ref{eq:u_rms}). We use $u'_{\rm DNS}$ only to set and report the imposed noise. We normalize $\by_{\mathrm{norm}} = \bm{r}/u_{\mathrm{rms}}$ and use the normalized noise level $\sigma_{\mathrm{norm}} = \sigma_{\mathrm{obs}}/u_{\mathrm{rms}}$.

\subsubsection{Variance normalization for overlapping tiles}

For the unconditional prior we blend drift predictions from overlapping $32^3$ tiles at stride 16 using a three-dimensional Hann window. We subtract each tile's component means and rescale the fluctuations before applying the U-Net. For independent endpoints of unit RMS and zero expected inner product, the reference mean square along Eq.~(\ref{eq:ot_path}) is
\begin{equation}
    s_{\mathrm{exp}}^2(t) = (1 - t)^2 + t^2.
    \label{eq:expected_var}
\end{equation}
We use this reference to normalize the tile at its current flow time. For the centered tile $\tilde{\bx}_t$, we use
\begin{equation*}
\begin{aligned}
    \rho_{\mathrm{tile}} &= \mathrm{Var}(\tilde{\bx}_t)/s_{\mathrm{exp}}^2(t),\\
    s_{\mathrm{tile}} &= \max\big(\sqrt{0.5\,\rho_{\mathrm{tile}}+0.5},\,0.25\big).
\end{aligned}
\end{equation*}
We evaluate $s_{\mathrm{tile}}\,\bv_\theta(\tilde{\bx}_t/s_{\mathrm{tile}},t)$ before blending overlapping tiles. The Hann weights vary in space, so the blended drift need not inherit the zero interior divergence of each local curl. We therefore project the corrected endpoint on the full working grid.

\subsubsection{Adjoint interpolation and biharmonic correction}

For the linear path in Eq.~(\ref{eq:ot_path}), the exact target drift satisfies $\bx_1-\bx_t=(1-t)\bv^*$. At $t_k=k/K$ with $K=16$, we substitute the blended drift $\bv_k$ to estimate the normalized endpoint before applying the measurement correction,
\begin{equation}
    \hat{\bx}_1^{(k)} = \bx_{t_k} + (1 - t_k)\,\bv_k.
    \label{eq:x1_hat}
\end{equation}
To steer $\hat{\bx}_1^{(k)}$ toward the normalized sparse measurements $\by_{\mathrm{norm}}$ without backpropagating through the U-Net, we evaluate the observation residual $\bm{e}_k = \by_{\mathrm{norm}} - \bH(\hat{\bx}_1^{(k)})$ using an exact 3D trilinear interpolation operator $\bH$ defined at the continuous physical coordinates $\{\bx_m\}$. Its discrete transpose $\bH^\top$ scatters sensor residuals back onto the 8 surrounding grid vertices with identical trilinear weights, guaranteeing exact adjointness $\langle \bH \bu, \bm{e} \rangle = \langle \bu, \bH^\top \bm{e} \rangle$ to numerical precision ($1.24 \times 10^{-15}$).

In three dimensions, point evaluation is a continuous linear functional on $H^2(\bR^3)$. The free-space Green's function of the biharmonic operator is proportional to $-r$, where $r$ is the distance from the source.\cite{duchon1977splines}

We fit a biharmonic correction to the residuals at the probes using the regularization parameter
\begin{equation}
    \tau_k = \sigma_{\mathrm{norm}}^2 + \gamma_0 (1 - t_k)^2,
    \label{eq:tau_k}
\end{equation}
where $\gamma_0=0.08$. The second term decreases as $t_k$ approaches one. We use two forms of biharmonic regularization, depending on the number of probes.
\begin{itemize}
    \item \textit{Dense biharmonic spline ($M\leq3500$).} Let $\ell$ be the longest physical side of the working grid, measured between its first and last nodes. We use $d(\bx,\bx')=\|\bx-\bx'\|_2/\ell$ for both probe pairs and evaluation points. We solve an $(M+1)\times(M+1)$ system with kernel $\phi(d)=-d$, a constant polynomial term and diagonal ridge $\lambda_k=4\max(\tau_k,10^{-6})\,M^{-1/2}$. We evaluate $\delta\bx_1(\bx)=\bm c-\sum_{m=1}^M\bm w_m\,d(\bx,\bx_m)$ on the grid.
    \item \textit{Biharmonic correction on the grid ($M>3500$).} We seek a correction $\bm{q}$ that fits the probe residuals while penalizing its discrete Laplacian. The objective is
    \begin{equation*}
        \tfrac12\|\bH\bm{q}-\bm{e}_k\|_2^2
        +\tfrac{\alpha_k}{2}\|(-\Delta_{\rm N})\bm{q}\|_2^2 .
    \end{equation*}
    Setting its gradient to zero gives the system for $\bm{q}=\delta\bx_1$,
    \begin{equation}
        \left(\bH^\top \bH + \alpha_k (-\Delta_{\mathrm{N}})^2\right) \delta\bx_1 = \bH^\top \bm{e}_k,
        \label{eq:biharmonic_pcg}
    \end{equation}
    with $\alpha_k = 0.01\,d_g + 0.15\,\tau_k\,d_g^2$, where $-\Delta_{\mathrm{N}}$ is the symmetric positive semidefinite discrete Laplacian with homogeneous Neumann boundary conditions. Because $-\Delta_{\mathrm{N}}$ is diagonalized exactly by the 3D Type II Discrete Cosine Transform ($\mathcal{C}_{3\mathrm{D}}$) with eigenvalues
    \begin{equation}
        \mu(\bm{m}) = \sum_{\xi \in \{x,y,z\}} 2\!\left[1 - \cos\!\left(\frac{\pi m_\xi}{n_\xi}\right)\right],
        \label{eq:dct_eig}
    \end{equation}
    we can invert a simpler operator in the cosine basis. We replace $\bH^\top\bH$ by $\max(\bar{\rho},10^{-4})I$ only in the preconditioner. The inverse preconditioner used in the conjugate gradient iterations is
    \begin{equation}
        \mathcal{M}^{-1}(\bm{r}) = \mathcal{C}_{3\mathrm{D}}^{-1}\!\left(\frac{\mathcal{C}_{3\mathrm{D}}(\bm{r})}{\max(\bar{\rho}, 10^{-4}) + \alpha_k \mu^2}\right)
        \label{eq:dct_precond}
    \end{equation}
    where $\bm{r}$ is the linear system residual. We use the stopping criterion $\langle \bm{r}, \mathcal{M}^{-1}\bm{r}\rangle < \epsilon^2 \langle \bm{r}_0, \mathcal{M}^{-1}\bm{r}_0\rangle$ with $\epsilon = 10^{-4}$ and at most 50 iterations for the residual correction. The transform costs $O(N\log N)$ per iteration and the sensor interpolation and scatter cost $O(M)$.
\end{itemize}

\subsubsection{Projection onto the discrete solenoidal subspace}

After forming the corrected endpoint estimate
\begin{equation}
\begin{aligned}
    \tilde{\bx}_1^{(k)} &= \hat{\bx}_1^{(k)} + \omega_k\,\delta\bx_1, \\
    \omega_k &= 0.35 + 0.65\,t_{k+1},
\end{aligned}
\label{eq:guided_x1}
\end{equation}
with $\omega_k$ increasing to one at the final step, we project onto the kernel of the interior divergence operator. The orthogonal projection in the discrete $L^2$ inner product is
\begin{equation}
    \mathcal{P}_{\mathrm{div}}(\bu) = \bu - D_h^\top (D_h D_h^\top)^{-1} D_h \bu,
    \label{eq:exact_helmholtz}
\end{equation}
where $D_h$ is the interior operator in (\ref{eq:div_central}) and $D_h^\top$ is its algebraic adjoint. We solve $(D_h D_h^\top)\phi = D_h\bu$ by batched conjugate gradient with a relative residual tolerance of $10^{-6}$ and at most 60 iterations during reconstruction. Before the final projection, we apply a separable filter with weights $[0.06,0.88,0.06]$ along each axis to suppress the checkerboard mode at the Nyquist wavenumber. The ODE update is
\begin{equation}
    \bx_{t_{k+1}} = \bx_{t_k} + \Delta t\,\frac{\mathcal{P}_{\mathrm{div}}(\tilde{\bx}_1^{(k)}) - \bx_{t_k}}{1 - t_k},
    \label{eq:ode_step}
\end{equation}
with $\bx_1 = \mathcal{P}_{\mathrm{div}}(\tilde{\bx}_1^{(K-1)})$ at $k = K - 1$. The Euler procedure is summarized in Table~\ref{tab:algorithm}.

\subsection{Conditioning the flow on an interpolated velocity}
\label{sec:bridge}

In the preceding sampler the initial fluctuations are independent of the measurements. In a second formulation (UniTurbFlow v2), the measurements also determine the center of the initial distribution and enter the drift network. We refer to the separately trained conditional bridge experiment as R1.

\paragraph{Starting estimate during training.}
The bridge and its supervised control use a dimensionless estimate $\mathbf b$ of a normalized $32^3$ training patch $\mathbf z_1$ (Fig.~\ref{fig:framework}(a)). We simulate measurements on the patch using random points, planar layouts, short straight tracks or random points with added Gaussian noise. We fit the masked values by 28 PCG iterations of the biharmonic system in Eq.~(\ref{eq:biharmonic_pcg}), with $\tau_{\rm base}=\sigma_{\rm patch}^2+10^{-4}$, where $\sigma_{\rm patch}$ is the noise standard deviation in patch units. We then apply the Helmholtz projection with tolerance $10^{-5}$ and at most 35 iterations. This gives $\mathbf b$ directly in the coordinates of the detrended, normalized patch.

To generate distinct fields from the same measurements, we perturb
the starting estimate. Let $d$ denote the distance to the
nearest probe in grid cells and $D=\tanh(d/6)$. We filter a random
vector potential according to a scale descriptor $\gamma$ derived from
second-order velocity increments. We multiply the potential by
$0.25+0.75D$ before taking its discrete curl. After centering and
rescaling the result to unit root-mean-square amplitude, we obtain
$\boldsymbol{\eta}$. This construction reduces the amplitude of the
potential near measurements. It leaves a finite velocity correction
possible at the probes.

For the normalized target $\mathbf{z}_1$, the bridge
and its target drift are
\begin{align}
  \mathbf{z}_0 &= \mathbf{b}+0.28\,\boldsymbol{\eta},\\
  \mathbf{z}_t &= (1-t)\mathbf{z}_0+t\mathbf{z}_1,\qquad 0\leq t\leq 1,\\
  \mathbf{v}^{*} &= \mathbf{z}_1-\mathbf{z}_0 .
\end{align}
Here $t$ parametrizes transport between fields at a single physical
instant. A three-dimensional U-Net takes $\mathbf{z}_t$, $\mathbf{b}$
and $D$ as spatial inputs, with additional conditioning on $t$ and the
increment slope. Its output potential defines the drift through a
centered discrete curl. Training penalizes errors in the drift and its
spatial gradients, discrepancies in the radial log spectrum of the
estimated endpoint, and the squared amplitude of the potential.
We weight the drift, gradient, spectrum and potential losses by $1$, $0.40$, $0.12$ and $10^{-5}$, respectively, with an additional factor $t^2$ on the spectrum term. The scale descriptor comes from the target patch during training and from pairs of measured velocities at inference.

\paragraph{Starting estimate and sampling at inference.}
We first fit and project the background $\mathbf c$ using all measurements on the $128^3$ block. With $H_S$ denoting restriction to the probes, we form $\mathbf r=(\by-H_S\mathbf c)/s$. Here $s=u_{\rm rms}$ is the noise-corrected probe residual scale with the lower bounds in Eq.~(\ref{eq:u_rms}). In Fig.~\ref{fig:framework}(b), $\mathcal B$ denotes the biharmonic fit to these residuals. Projecting this fit gives $\mathbf b$ on the full block. For the noiseless R1 measurements, $\tau_{\rm base}=10^{-4}$. The R1 projections use tolerance $10^{-6}$ and at most 150 iterations.

We initialize the full grid with $\mathbf z_0=\mathbf b+0.28\,\boldsymbol\eta$. The estimate $\mathbf b$, the distance map $D$ and the increment slope $\gamma_{\rm obs}$ remain fixed throughout a reconstruction. We evaluate the bridge on overlapping $32^3$ tiles at stride 16. On each tile we subtract the component means of $\mathbf b$ from both $\mathbf z_t$ and $\mathbf b$. We divide both fields by the same factor $\sqrt{(1+V_t)/2}$ clipped to $[0.35,2.5]$, where $V_t$ is the mean square of the shifted state. We multiply the predicted drift by this factor before blending with Hann weights.

\paragraph{Guided Heun update.}
Figure~\ref{fig:framework}(c) shows the first step. Consider a drift evaluation at state $\mathbf z$ and time $t_j=j/16$ with $0\leq j\leq 15$. The blended drift gives the provisional endpoint $\hat{\mathbf z}_1=\mathbf z+(1-t_j)\mathbf v_\theta$. We fit the biharmonic correction to $\mathbf r-H_S\hat{\mathbf z}_1$ with $\tau=0.08(1-t_j)^2$ for the noiseless R1 observations. Let $\mathbf z_1^{\,g}(\mathbf z,j)$ denote the endpoint after weighting the correction by $0.35+0.65\,t_{j+1}$ and projecting as in Eq.~(\ref{eq:exact_helmholtz}). The corresponding guided drift is
\begin{equation*}
 \mathbf g_j(\mathbf z)=
 \frac{\mathbf z_1^{\,g}(\mathbf z,j)-\mathbf z}{1-t_j}.
\end{equation*}
With $\Delta t=1/16$ and $\mathbf z^{k}=\mathbf z_{t_k}$, the first 15 steps ($k=0,\ldots,14$) are
\begin{align*}
 \mathbf z^{p}&=\mathbf z^{k}+\Delta t\,\mathbf g_k(\mathbf z^{k}),\\
 \mathbf z^{k+1}&=\mathbf z^{k}+\tfrac{\Delta t}{2}
  \big[\mathbf g_k(\mathbf z^{k})+\mathbf g_{k+1}(\mathbf z^{p})\big].
\end{align*}
At the predicted state $\mathbf z^{p}$ we recompute the endpoint, residual, correction and projection at $t_{k+1}$, using $t_{k+2}$ in the correction weight.

At step 16 we evaluate the guided endpoint once from $\mathbf z^{15}$ at $t_{15}$ and take it as $\mathbf z_{\rm final}$. We apply the separable filter $[0.03,0.94,0.03]$ before projection only in this last evaluation and only if $\gamma_{\rm obs}>1.15$. Each realization thus requires 31 evaluations of the drift over the full grid. We restore physical units as $\mathbf c+s\mathbf z_{\rm final}$. The R1 supervised U-Net predicts a single residual added to $\mathbf b$ and uses the same background, distance map and final projection.

\subsection{Interior pressure and ensemble uncertainty}
\label{sec:pressure_uq}

We use the reconstructed velocities to estimate interior pressure and quantify variation across realizations.

\paragraph{Interior pressure with prescribed boundary values.} For constant density with $\rho=1$, the divergence of the incompressible Navier--Stokes momentum equation gives
\begin{equation}
\begin{aligned}
    \nabla^2 p &= -\nabla \cdot \big((\bu \cdot \nabla)\bu\big) \\
               &= -\frac{\partial u_i}{\partial x_j}\frac{\partial u_j}{\partial x_i},
\end{aligned}
\label{eq:poisson}
\end{equation}
where the second equality follows from $\nabla\cdot\bu=0$. We compute the source from the reconstructed velocity and solve the interior Poisson problem using a 3D type-I discrete sine transform (DST-I). We prescribe the DNS pressure on all six faces and evaluate the correlation on interior grid points. To isolate the contribution of the boundary data to the interior pressure, we repeat the solve with a zero source. A further solve uses the DNS velocity gradients as its source. Both controls use the same grid and face values. For a $32^3$ isotropic DNS check at $t_{\mathrm{idx}}=100$, the DNS velocity source gives an interior pressure correlation of $0.9995$ and a relative $L_2$ error of $0.96\%$.

\paragraph{Ensemble mean and spread.}
For each set of measurements we keep the trained model and probe values fixed and vary the random initial field. Each run yields one velocity realization $\hat{\bu}^{(e)}$. We average the first $E$ realizations pointwise,
\[
 \bar{\bu}_E(\bx)=\frac{1}{E}\sum_{e=1}^{E}\hat{\bu}^{(e)}(\bx).
\]
E1 denotes the first realization. E8 and E64 denote the mean velocity fields for $E=8$ and $E=64$, respectively. Thus $E$ counts reconstructions of the same snapshot, whereas $K$ counts the integration steps in each run. Unless stated otherwise, we compute $Q$, vorticity and the energy spectrum from each reported velocity field after any averaging.

The prototype uses eight realizations. By linearity, the discrete divergence of $\bar{\bu}=\bar{\bu}_E$ equals the mean of the individual divergences on the working grid. For $E\geq2$, the pointwise ensemble spread is
\begin{equation}
    \sigma_{\mathrm{ens}}(\bx) = \left[\frac{1}{3(E-1)}\sum_{e=1}^E \|\hat{\bu}^{(e)}(\bx) - \bar{\bu}(\bx)\|_2^2\right]^{1/2}
    \label{eq:uq_std}
\end{equation}
We correlate the scalar spread in Eq.~(\ref{eq:uq_std}) with the local error magnitude of the ensemble mean. For interval coverage we use the sample standard deviation $s_j(\bx)$ of each velocity component $j$ across the $E$ draws, with divisor $E-1$. The nominal 95\% interval is $\bar u_j(\bx)\pm1.96\,s_j(\bx)$. The prototype implementation adds $10^{-8}$ to $s_j$ before multiplication. Coverage is the fraction of DNS component values inside their respective intervals.

\section{Experimental Setup and Baselines}
\label{sec:setup}

\subsection{Datasets and training splits}
\label{sec:datasets}

All experiments use direct numerical simulation (DNS) data from the Johns Hopkins Turbulence Databases (JHTDB).\cite{li2008jhtdb,graham2016channel} To prevent temporal leakage, we enforce strict chronological splits on the forced isotropic turbulence dataset (\texttt{isotropic1024coarse}, $1024^3$ grid on $[0, 2\pi]^3$, $Re_\lambda \approx 433$, $\nu = 1.85\times 10^{-4}$, 5028 stored snapshots):
\begin{itemize}
    \item \textit{Training set:} Two $32^3$ velocity subvolumes at each of eight time indices from 100 to 2900, for a total of 16 subvolumes in the first 58\% of the simulation.
    \item \textit{Validation set:} A $32^3$ velocity and pressure cube at $t_{\mathrm{idx}} = 3850$, withheld from training.
    \item \textit{Isotropic test set:} Unseen future $48^3$ velocity and pressure cube at $t_{\mathrm{idx}} = 4600$ (origin $(251, 251, 251)$, stride $1$). Testing on $48^3$ directly probes zero-shot scaling to larger domains, since the $32^3$ prior must be evaluated on overlapping tiles.
    \item \textit{Zero-shot channel flow test set:} Wall-bounded turbulent channel flow (\texttt{channel},\cite{graham2016channel} $Re_\tau \approx 1000$, $2048 \times 512 \times 1536$ grid, $\nu = 5\times 10^{-5}$) unseen during training. We extract a physical $32^3$ cube from the outer and core shear layer ($y \in [-0.5852, -0.2048]$) at $t_{\mathrm{idx}} = 500$ with uniform isotropic spacing $h = \Delta x = 2\Delta z = \pi/256 \approx 0.01227$. The native streamwise $x$ coordinates and every second spanwise $z$ coordinate are retained without interpolation, while the denser Chebyshev wall-normal $y$ profile is resampled by 1D cubic spline, eliminating distortion of the cell aspect ratio without upsampling coarser axes.
\end{itemize}

This split applies to the prototype on a GeForce RTX 4050. For the scaled prior (Step~6) on a 32~GB GeForce RTX 5090, we trained on $32^3$ patches from 16 isotropic $128^3$ subvolumes at database time indices 100 through 3100. The network has a base width of 64 channels. The 12 native-grid sources support all three effective strides. The other four sources were stored at stride 2. This gives 12, 16 and 16 eligible volumes at strides 1, 2 and 4, respectively, with repeated use of the same source volumes. We reserved a $64^3$ isotropic subvolume at index 3850 for validation. The two $128^3$ test cubes start at $(201,201,201)$ at index 4600 and $(551,351,451)$ at index 4900. The smaller $48^3$ prototype test cube lies entirely inside the first of these at the same time. The two tests therefore share DNS data. For this larger set of experiments we trained the main curl model, a unit-stride curl model and a velocity model with a soft divergence penalty for 25,000 updates each. The corresponding supervised U-Net received 6000 updates. The conditional bridge and its control use separately trained weights.

\paragraph{Conditional bridge experiment (R1).}
We trained both v2 networks from initialization on one RTX 5090, using batches of 16 patches and the same 16 source volumes as the larger prior. Twelve sources had native spacing and four had twice that spacing. We used the final exponential moving averages after 25\,000 updates for the bridge and 10\,000 for its supervised control. The supervised loss weights velocity, gradient and spectrum errors by 1, 0.40 and 0.05. The networks differ in loss, training budget and inference procedure. This comparison evaluates the two reconstruction methods as a whole.

We reused the $128^3$ subvolume at index 4900 and the same 32\,768 noiseless three-component measurements as in the original random layout. The test time follows all training times, but this field had already been examined during development. Its grid overlaps the training volumes at indices 1100 and 2900. We saved the supervised prediction and 64 realizations of the conditional bridge. In R1, E1 uses seed 42, E8 averages seeds 42--49 and E64 averages seeds 42--105. Both means include E1, and all three estimates use the same trained bridge and measurements.

\subsection{Prototype training and comparison baselines}
\label{sec:baselines}

We train \textsc{CurlUNet3D} (17.11M parameters) for 2000 AdamW steps (batch size 4, learning rate $3\times 10^{-4}$ with cosine decay to $10^{-5}$, weight decay $10^{-4}$, exponential moving average decay $0.995$, gauge regularization $\lambda_g = 10^{-5}$) in \texttt{bfloat16} mixed precision. Peak allocated GPU memory was 1.40~GiB on the RTX 4050.

We compare the first realization (E1) and the mean velocity of eight realizations (E8) of \textsc{UniTurbFlow} with four baselines. Each realization uses 16 integration steps. All methods use the same probe locations and noise values.
\begin{enumerate}
    \item \textbf{Voronoi-NN:} Assignment of each grid point to its nearest sensor (3D Voronoi tessellation), representing the discrete input commonly supplied to neural reconstructors based on Voronoi diagrams.\cite{fukami2021voronoi}
    \item \textbf{RBF-IsoDivFree.} We fit a regularized biharmonic radial basis interpolant with kernel $\phi(r)=-r$ and apply the nonperiodic Helmholtz projection in Eq.~(\ref{eq:exact_helmholtz}). The iterative solve uses a relative tolerance of $10^{-6}$ and at most 80 iterations. The projected field can retain a small divergence.
    \item \textbf{Supervised-UNet3D:} A deterministic 3D U-Net of matched capacity (17.1M parameters) trained directly on pairs of velocity fields interpolated by Voronoi tessellation and binary observation masks (4 input channels) to regress dense reference velocity across randomized 1\%--5\% clean observation sparsities (800 steps on the identical training split).
    \item \textbf{Masked DDIM.} We adapt the masking strategy of Amor{\'o}s-Trepat \textit{et al.}\cite{amoros2026guiding} to the same trained \textsc{CurlUNet3D} backbone using 100 deterministic DDIM steps.\cite{song2021ddim} The flow velocities are converted to DDIM predictions using the corresponding signal-to-noise ratios. This control isolates the sampling and guidance procedure. It uses our trained prior without fitting a separate diffusion model.
\end{enumerate}

\begin{table*}[!tbp]
\caption{\label{tab:indist}Quantitative benchmark on unseen future $48^3$ forced isotropic turbulence (\texttt{isotropic1024coarse}, $t_{\mathrm{idx}}=4600$), reconstructed zero-shot from the $32^3$ local prior across six observation regimes. Boldface marks the best value per metric in each task (excluding Voronoi-NN's trivial $0.0000$ clean sensor copy on P-RMSE). The noisy rows give the imposed standard deviation $\sigma_{\rm obs}$ in units of $u'_{\rm DNS}$. For UniTurbFlow, E1 is a single realization and E8 is the pointwise mean of eight velocity fields. Each realization takes 16 steps.}
\begin{ruledtabular}
\begin{tabular}{llccccccc}
Task & Method & RMSE ($\downarrow$) & P-RMSE ($\downarrow$) & \shortstack{Rel.\ Div.\\($\downarrow$)} & \shortstack{$E(k)$ Log-$L_2$\\($\downarrow$)} & $Q$-W1 ($\downarrow$) & $p_{\mathrm{corr}}$ ($\uparrow$) & Time (s) \\
\hline
\multirow{6}{*}{\shortstack[l]{Clean 5.0\%\\($M=5530$)}}
  & Voronoi-NN        & 0.0699 & 0.0000 & 42.13\% & 1.276 & 0.441 & 0.4739 & 0.02 \\
  & RBF-IsoDivFree    & 0.0352 & 0.0124 & \textbf{0.00\%} & 0.662 & 0.198 & 0.9958 & 4.55 \\
  & Supervised-UNet3D & 0.0397 & 0.0325 & 4.60\%  & 1.185 & \textbf{0.099} & 0.9972 & 0.67 \\
  & Masked DDIM   & 0.0542 & 0.0423 & 31.95\% & 0.748 & 0.201 & 0.8129 & 14.45 \\
  & UniTurbFlow E1    & 0.0342 & 0.0131 & \textbf{0.00\%} & \textbf{0.486} & 0.127 & 0.9973 & 4.20 \\
  & UniTurbFlow E8  & \textbf{0.0300} & \textbf{0.0118} & \textbf{0.00\%} & 0.783 & 0.144 & \textbf{0.9976} & 33.57 \\
\hline
\multirow{6}{*}{\shortstack[l]{Clean 1.56\%\\($M=1728$)}}
  & Voronoi-NN        & 0.0971 & 0.0000 & 46.24\% & 1.323 & 0.594 & 0.3573 & 0.01 \\
  & RBF-IsoDivFree    & 0.0605 & 0.0211 & \textbf{0.00\%} & 0.982 & 0.318 & 0.9876 & 0.35 \\
  & Supervised-UNet3D & 0.0612 & 0.0352 & 5.44\%  & 1.157 & \textbf{0.173} & 0.9925 & 0.17 \\
  & Masked DDIM   & 0.0781 & 0.0444 & 37.76\% & 0.775 & 0.241 & 0.6906 & 14.42 \\
  & UniTurbFlow E1    & 0.0612 & 0.0154 & \textbf{0.00\%} & \textbf{0.514} & 0.174 & 0.9920 & 5.70 \\
  & UniTurbFlow E8  & \textbf{0.0531} & \textbf{0.0139} & \textbf{0.00\%} & 0.932 & 0.219 & \textbf{0.9927} & 45.63 \\
\hline
\multirow{6}{*}{\shortstack[l]{Clean 0.5\%\\($M=553$)}}
  & Voronoi-NN        & 0.1310 & 0.0000 & 48.91\% & 1.396 & 0.755 & 0.3078 & 0.01 \\
  & RBF-IsoDivFree    & 0.0910 & 0.0301 & \textbf{0.00\%} & 1.391 & 0.431 & 0.9718 & 0.11 \\
  & Supervised-UNet3D & 0.0984 & 0.0349 & 6.87\%  & 1.089 & 0.261 & 0.9776 & 0.17 \\
  & Masked DDIM   & 0.1163 & 0.0437 & 39.62\% & 0.807 & 0.282 & 0.6544 & 14.39 \\
  & UniTurbFlow E1    & 0.1012 & 0.0220 & \textbf{0.00\%} & \textbf{0.531} & \textbf{0.246} & 0.9760 & 4.61 \\
  & UniTurbFlow E8  & \textbf{0.0859} & \textbf{0.0178} & \textbf{0.00\%} & 1.080 & 0.338 & \textbf{0.9788} & 36.87 \\
\hline
\multirow{6}{*}{\shortstack[l]{Noisy 5.0\%\\($0.3\,u'_{\rm DNS}$)}}
  & Voronoi-NN        & 0.0958 & 0.0660 & 48.11\% & 1.485 & 0.921 & 0.3000 & 0.01 \\
  & RBF-IsoDivFree    & 0.0477 & 0.0476 & \textbf{0.00\%} & \textbf{0.356} & 0.167 & 0.9938 & 4.23 \\
  & Supervised-UNet3D & 0.0497 & 0.0440 & 5.08\%  & 0.993 & \textbf{0.061} & \textbf{0.9954} & 0.42 \\
  & Masked DDIM   & 0.0705 & 0.0657 & 42.63\% & 0.949 & 0.435 & 0.5564 & 14.34 \\
  & UniTurbFlow E1    & 0.0522 & 0.0410 & \textbf{0.00\%} & 0.492 & 0.174 & 0.9931 & 4.52 \\
  & UniTurbFlow E8  & \textbf{0.0473} & \textbf{0.0384} & \textbf{0.00\%} & 0.796 & 0.204 & 0.9937 & 36.17 \\
\hline
\multirow{6}{*}{\shortstack[l]{Noisy 5.0\%\\($0.6\,u'_{\rm DNS}$)}}
  & Voronoi-NN        & 0.1488 & 0.1319 & 53.26\% & 1.800 & 2.534 & 0.1728 & 0.02 \\
  & RBF-IsoDivFree    & 0.0673 & 0.0783 & \textbf{0.00\%} & \textbf{0.476} & 0.110 & \textbf{0.9894} & 4.13 \\
  & Supervised-UNet3D & 0.0742 & 0.0700 & 6.05\%  & 0.705 & \textbf{0.103} & 0.9882 & 0.47 \\
  & Masked DDIM   & 0.1071 & 0.1125 & 54.62\% & 1.265 & 1.164 & 0.2852 & 14.32 \\
  & UniTurbFlow E1    & 0.0721 & 0.0639 & \textbf{0.00\%} & 0.527 & 0.231 & 0.9855 & 6.70 \\
  & UniTurbFlow E8  & \textbf{0.0649} & \textbf{0.0586} & \textbf{0.00\%} & 0.958 & 0.282 & 0.9867 & 53.62 \\
\hline
\multirow{6}{*}{\shortstack[l]{Ortho 2D PIV\\(6.12\%, $M=6769$)}}
  & Voronoi-NN        & 0.1852 & 0.0000 & 41.45\% & 0.897 & 0.308 & 0.6599 & 0.15 \\
  & RBF-IsoDivFree    & 0.1581 & 0.0369 & \textbf{0.00\%} & 0.489 & 0.370 & 0.9529 & 13.27 \\
  & Supervised-UNet3D & 0.1717 & 0.0420 & 11.58\% & 1.251 & 0.246 & 0.9409 & 0.57 \\
  & Masked DDIM   & 0.1863 & 0.0414 & 15.19\% & \textbf{0.459} & \textbf{0.067} & 0.9130 & 14.43 \\
  & UniTurbFlow E1    & 0.1665 & 0.0210 & \textbf{0.00\%} & 0.512 & 0.281 & 0.9496 & 20.07 \\
  & UniTurbFlow E8  & \textbf{0.1488} & \textbf{0.0176} & \textbf{0.00\%} & 0.765 & 0.408 & \textbf{0.9561} & 160.56 \\
\end{tabular}
\end{ruledtabular}
\end{table*}

\subsection{Prototype tasks and physical metrics}
\label{sec:metrics}

We evaluate six settings on the $48^3$ isotropic subvolume and four on the $32^3$ channel subvolume. Both use noiseless random sampling at 5.0\%, 1.56\% and 0.5\%, as well as 5.0\% random sampling with $\sigma_{\rm obs}=0.3\,u'_{\rm DNS}$. The two further isotropic settings use 5.0\% random sampling with $\sigma_{\rm obs}=0.6\,u'_{\rm DNS}$ and three noiseless orthogonal central planes covering 6.12\% of the grid ($M=6769$).

We report the following metrics and the measured wall time on the RTX 4050.
\begin{itemize}
    \item \textbf{RMSE:} Global 3D velocity root-mean-square error over the full domain.
    \item \textbf{P-RMSE:} Pointwise RMSE evaluated against clean reference truth at sensor locations (quantifying both clean data fidelity and sensor denoising under noise).
    \item \textbf{Rel.\ Div.} We compute the velocity gradient $G$ by second-order differences in physical coordinates and exclude two grid layers at each face. We divide the spatial RMS of $\mathrm{tr}(G)$ by the spatial RMS of the pointwise Frobenius norm $\|G\|_F$ plus $10^{-12}$. The tables report the ratio as a percentage. A value of $0.00\%$ can result from rounding.
    \item \textbf{$E(k)$ Log-$L_2$:} Root-mean-square error between $\log_{10} E_{\mathrm{pred}}(k)$ and $\log_{10} E_{\mathrm{true}}(k)$ over 3D radial shell spectra windowed with a Hann filter.
    \item \textbf{$Q$-W1.} We compute $Q=(\|\bm{\Omega}\|_F^2-\|\bm S\|_F^2)/2$ from the antisymmetric and symmetric parts of the velocity gradient.\cite{hunt1988eddies} We divide both the predicted and reference values by $\mathrm{std}(Q_{\rm DNS})+10^{-12}$ and compute the first Wasserstein distance between the resulting empirical distributions.
    \item \textbf{$p_{\mathrm{corr}}$:} Pearson correlation of reconstructed and reference pressure at interior grid points, with DNS pressure prescribed on the subvolume boundaries for the Dirichlet solve (\ref{eq:poisson}).
    \item \textbf{UQ $r$:} Spatial Pearson correlation between the pointwise ensemble spread $\sigma_{\mathrm{ens}}(\bx)$ and the error magnitude of the ensemble mean, $\|\bar{\bu}(\bx)-\bu(\bx)\|_2/\sqrt{3}$. We report componentwise interval coverage as defined in Sec.~\ref{sec:pressure_uq}.
\end{itemize}

\begin{figure*}[!tbp]
    \centering
    \includegraphics[width=\textwidth]{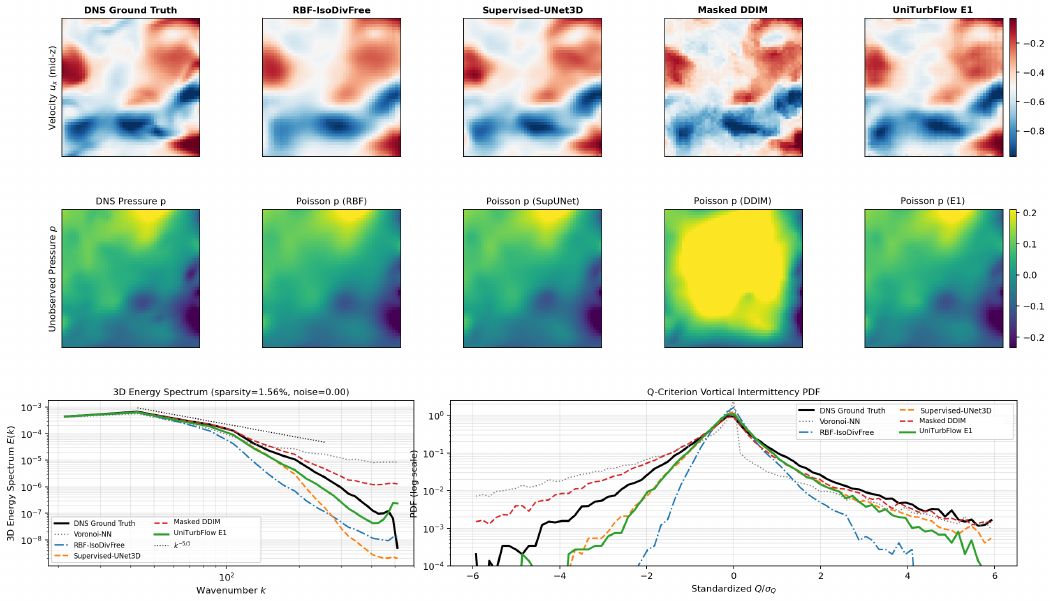}
    \caption{\label{fig:iso48}Reconstruction of $48^3$ forced isotropic turbulence at 1.56\% noiseless sampling ($M=1728$, $t_{\mathrm{idx}}=4600$). The top row shows midplane slices of the $x$ component of velocity $u_x$. The middle row shows pressure recovered using the same prescribed DNS boundary values for each method. The last row shows radial energy spectra and $Q$ distributions scaled by the DNS standard deviation. UniTurbFlow E1 shows the first realization throughout. Masked DDIM uses the same trained prior.}
\end{figure*}

\subsection{Location and scale of reconstruction errors}
\label{sec:bandmetrics}

For the original $1/64$ layouts at indices 4600 and 4900 we rescored the projected radial basis function (RBF) interpolant and one realization from the larger unconditional prior (Step~6). As an additional control, we used inverse distance weighting (IDW) with the eight nearest probes and weights proportional to inverse squared distance. We computed nonperiodic Euclidean distances from the stored physical coordinates and resolved ties by probe index. IDW copies the readings at the probes and uses no projection. All three methods used identical observations within each subvolume. We compute thresholds separately for each evaluation from the corresponding DNS field.

For these comparisons and R1 we report componentwise velocity RMSE over the full volume ($R$) and over all nodes except the probes ($R_{\rm off}$). We average velocities before taking derivatives or computing $Q$ for an ensemble mean. We evaluate $Q=-\mathrm{tr}[(\nabla_h\bu)^2]/2$ by centered differences on the $126^3$ interior nodes, including probes.

Let $q_*$ denote the specified percentile of DNS $Q$. At a fixed threshold we apply the same cutoff to both fields. The original Step~6 comparisons in Table~\ref{tab:q_thresholds} and Supplementary Table~S2 use $Q>q_*$. The separate drift comparison also uses a strict inequality within its evaluation region. The rescored fields in Table~\ref{tab:astra_controls} and the R1 fields in Table~\ref{tab:r1} use $Q\geq q_*$ with the DNS 99th percentile. Intersection over union (IoU) at a fixed threshold measures agreement in both location and extent.

For the equal-volume comparison in Tables~\ref{tab:astra_controls} and~\ref{tab:r1}, we retained all nodes at or above each field's own 99th percentile. In Table~\ref{tab:matchednew} and in the repeated-layout and drift comparisons we selected the highest predicted $Q$ values up to the exact number of reference nodes. Average precision (AP) evaluates the full ranking by predicted $Q$ against the binary DNS region.

For each velocity component we subtract its spatial mean, apply a separable Hann window of unit root-mean-square amplitude and compute the Fourier transform. We assign each mode to the nearest integer radius. Let $W$ and $U$ collect the complex coefficients of all three components in a shell or band for the reconstructed and DNS fields. We define
\begin{align}
 r &= \frac{\|W\|_2^2}{\|U\|_2^2}, &
 c &= \frac{\mathrm{Re}\langle W,U\rangle}{\|U\|_2^2}, \\
 e^2 &= \frac{\|W-U\|_2^2}{\|U\|_2^2}=1+r-2c, &
 \rho &= c/\sqrt{r}.
 \label{eq:banderror}
\end{align}
The power ratio $r$ alone cannot measure alignment with DNS. The normalized inner product $\rho$ measures alignment when both norms are nonzero. A zero prediction gives $e=1$. We form band errors from the summed squared norms, so that shells with negligible DNS energy carry little weight.

\paragraph{Fine-scale vorticity inside reference regions.}
For the comparison at index 4900 in Table~\ref{tab:matchednew}, we used the fixed DNS threshold $Q\geq q_*$ and identified elongated connected regions as specified in Appendix~\ref{sec:astra_e8_protocol}. We kept the union of all qualifying DNS regions, including those with no predicted match. This mask was common to all estimates. We subtracted each velocity component's spatial mean, applied the same Hann window as in Eq.~(\ref{eq:banderror}) and computed the curl in Fourier space over the full block. We retained shells 49--58 and transformed the resulting vector field back to physical space before restricting it to the mask. For the first group of eight draws we also repeated this calculation in shells 17--32 and 33--48, keeping the reference regions and the matches from the unfiltered fields fixed. We report the relative $L_2$ error and the normalized inner product of these vectors, pooling components and voxels within the mask. This calculation takes the curl of the windowed velocity. The vorticity magnitudes in Fig.~\ref{fig:orthonew} instead use centered differences of the unwindowed velocity.

\begin{table*}[!tbp]
\caption{\label{tab:channel}Zero-shot evaluation on wall-bounded turbulent channel flow (\texttt{channel}, $Re_\tau = 1000$, physical $32^3$ outer and core cube, $t_{\mathrm{idx}} = 500$). All learned models were trained exclusively on forced isotropic turbulence and applied without any retraining. The noisy rows give the imposed standard deviation $\sigma_{\rm obs}$ in units of $u'_{\rm DNS}$. For UniTurbFlow, E1 is a single realization and E8 is the pointwise mean of eight velocity fields. Each realization takes 16 steps.}
\begin{ruledtabular}
\begin{tabular}{llccccccc}
Task & Method & RMSE ($\downarrow$) & P-RMSE ($\downarrow$) & \shortstack{Rel.\ Div.\\($\downarrow$)} & \shortstack{$E(k)$ Log-$L_2$\\($\downarrow$)} & $Q$-W1 ($\downarrow$) & $p_{\mathrm{corr}}$ ($\uparrow$) & Time (s) \\
\hline
\multirow{6}{*}{\shortstack[l]{Clean 5.0\%\\($M=1638$)}}
  & Voronoi-NN        & 0.0151 & 0.0000 & 42.19\% & 1.152 & 0.198 & 0.4992 & 0.01 \\
  & RBF-IsoDivFree    & 0.0088 & 0.0025 & \textbf{0.00\%} & 0.700 & 0.142 & 0.9583 & 0.13 \\
  & Supervised-UNet3D & 0.0091 & 0.0063 & 4.99\%  & 1.236 & 0.116 & 0.9683 & 0.03 \\
  & Masked DDIM   & 0.0117 & 0.0077 & 31.96\% & 0.655 & \textbf{0.085} & 0.8579 & 2.04 \\
  & UniTurbFlow E1    & 0.0087 & 0.0022 & \textbf{0.00\%} & \textbf{0.463} & 0.097 & 0.9668 & 1.86 \\
  & UniTurbFlow E8  & \textbf{0.0075} & \textbf{0.0019} & \textbf{0.00\%} & 0.728 & 0.107 & \textbf{0.9702} & 14.89 \\
\hline
\multirow{6}{*}{\shortstack[l]{Clean 1.56\%\\($M=512$)}}
  & Voronoi-NN        & 0.0211 & 0.0000 & 47.16\% & 1.199 & 0.249 & 0.3294 & 0.01 \\
  & RBF-IsoDivFree    & 0.0142 & 0.0043 & \textbf{0.00\%} & 1.013 & 0.207 & 0.9240 & 0.07 \\
  & Supervised-UNet3D & 0.0144 & 0.0065 & 6.13\%  & 1.261 & 0.166 & 0.9336 & 0.03 \\
  & Masked DDIM   & 0.0176 & 0.0085 & 37.96\% & 0.665 & \textbf{0.099} & 0.7436 & 2.00 \\
  & UniTurbFlow E1    & 0.0157 & 0.0034 & \textbf{0.00\%} & \textbf{0.537} & 0.137 & 0.9310 & 1.07 \\
  & UniTurbFlow E8  & \textbf{0.0136} & \textbf{0.0031} & \textbf{0.00\%} & 0.937 & 0.163 & \textbf{0.9377} & 8.57 \\
\hline
\multirow{6}{*}{\shortstack[l]{Clean 0.5\%\\($M=164$)}}
  & Voronoi-NN        & 0.0274 & 0.0000 & 49.96\% & 1.292 & 0.303 & 0.2365 & 0.01 \\
  & RBF-IsoDivFree    & 0.0199 & 0.0056 & \textbf{0.00\%} & 1.390 & 0.256 & 0.8770 & 0.04 \\
  & Supervised-UNet3D & 0.0212 & 0.0060 & 8.33\%  & 1.124 & 0.199 & 0.8731 & 0.03 \\
  & Masked DDIM   & 0.0247 & 0.0080 & 39.34\% & 0.711 & \textbf{0.112} & 0.5551 & 2.00 \\
  & UniTurbFlow E1    & 0.0237 & 0.0036 & \textbf{0.00\%} & \textbf{0.574} & 0.146 & 0.8696 & 0.97 \\
  & UniTurbFlow E8  & \textbf{0.0191} & \textbf{0.0032} & \textbf{0.00\%} & 1.099 & 0.216 & \textbf{0.8895} & 7.74 \\
\hline
\multirow{6}{*}{\shortstack[l]{Noisy 5.0\%\\($0.3\,u'_{\rm DNS}$)}}
  & Voronoi-NN        & 0.0196 & 0.0124 & 47.63\% & 1.397 & 0.370 & 0.2914 & 0.01 \\
  & RBF-IsoDivFree    & 0.0109 & 0.0091 & \textbf{0.00\%} & 0.274 & 0.137 & 0.9516 & 0.10 \\
  & Supervised-UNet3D & 0.0108 & \textbf{0.0083} & 5.29\%  & 1.030 & 0.099 & \textbf{0.9641} & 0.03 \\
  & Masked DDIM   & 0.0148 & 0.0125 & 42.19\% & 0.872 & 0.175 & 0.6538 & 2.00 \\
  & UniTurbFlow E1    & 0.0118 & 0.0088 & \textbf{0.00\%} & 0.311 & \textbf{0.089} & 0.9596 & 1.85 \\
  & UniTurbFlow E8  & \textbf{0.0108} & 0.0087 & \textbf{0.00\%} & \textbf{0.233} & 0.094 & 0.9631 & 14.77 \\
\end{tabular}
\end{ruledtabular}
\end{table*}

\paragraph{Regional supervision of the velocity correction.}
We tested whether penalizing errors inside elongated regions improved the fine-scale motion reconstructed there. This six-fold development study used the twelve native-grid $128^3$ blocks already seen by both frozen R1 networks. On an RTX 4050 Laptop GPU we recomputed E8 (seeds 42--49) and the supervised estimate for one random layout of 32\,768 noiseless probes per block. Each fold withheld both blocks at one time from training the correction heads. For each training seed (7301 and 7302), the two heads shared their initialization and the order of the ten training blocks. We used the final weights after 1280 AdamW updates.

Both heads added the masked curl correction defined in Appendix~\ref{sec:astra_e8_protocol} to E8. The control minimized $L_{\rm joint}$, which combines velocity, complex Fourier, band power and $Q$ losses. The second head minimized
\[
 L_{\rm reg}=L_{\rm joint}+\tfrac12
 \left(e_{\mathcal R}^2+1-
 \frac{c_{\mathcal R}}{\sqrt{\max(r_{\mathcal R},10^{-4})}}\right).
\]
For each block, $\mathcal R$ was the union of all qualifying elongated DNS regions at the fixed 99th percentile of $Q$, including missed regions. We applied Eq.~(\ref{eq:banderror}) to the spectral curl vectors in shells 49--58 restricted to $\mathcal R$ after inverse transformation. The DNS mask entered only the loss and scoring. We evaluated $\rho_{\mathcal R}$ without the training floor.

We averaged block scores within each time and then weighted the six times equally. For each seed the primary criterion required a reduction of at least 5\% in mean full-volume velocity error $e$ in shells 49--58 relative to E8. To isolate the added term, we also required lower mean $e_{\mathcal R}$, higher mean $c_{\mathcal R}$ and $\rho_{\mathcal R}$, and lower $e_{\mathcal R}$ at five or more times relative to the joint loss alone.

\section{Results and Discussion}
\label{sec:results}

\subsection{Unconditional sampling and discrete mass conservation}
\label{sec:uncond}

We first checked whether the unconditional model preserved the discrete divergence constraint before any measurements were imposed. After 16 Euler steps from the EMA checkpoint, the $32^3$ samples had an interior divergence RMS of $1.124\times10^{-7}$ and a maximum absolute divergence of $7.525\times10^{-7}$ in \texttt{float32}. These values are consistent with the discrete curl identity on the working grid. The generated samples had a standard deviation of $0.935$. Training patches were normalized to unit RMS. During the 2000 training steps on the RTX 4050, the flow matching loss fell from $2.0023$ to $0.2541$.

\begin{figure*}[!tbp]
    \centering
    \includegraphics[width=\textwidth]{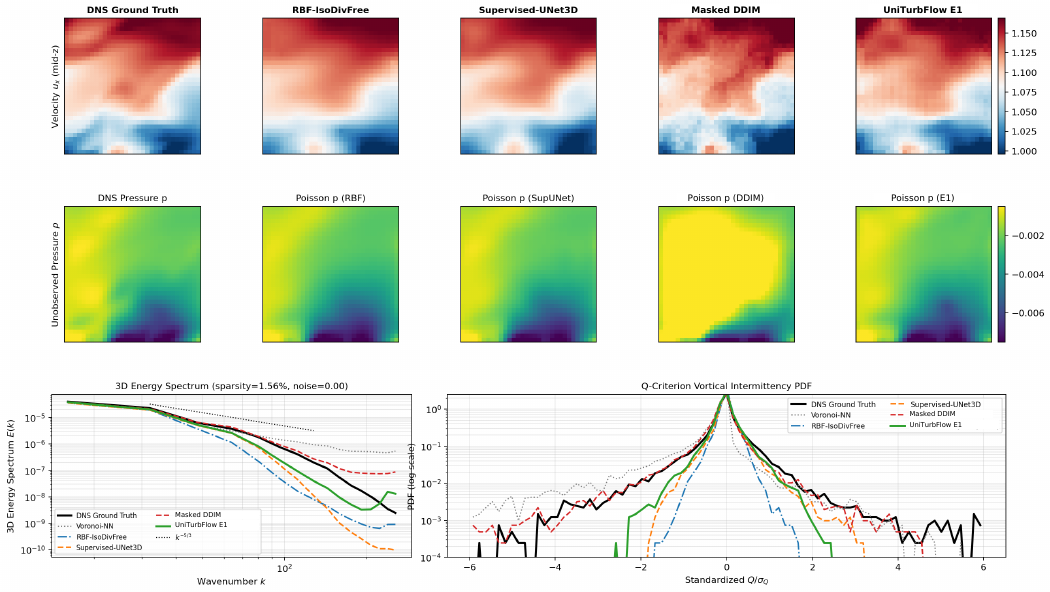}
    \caption{\label{fig:channel}Reconstruction of a $32^3$ outer and core subvolume of channel flow at $Re_\tau=1000$ and $t_{\mathrm{idx}}=500$, using 512 noiseless samples (1.56\%). The top row shows streamwise velocity, the middle row shows pressure from the Poisson solve with prescribed DNS boundary values, and the last row shows energy spectra and $Q$ distributions scaled by the DNS standard deviation. The UniTurbFlow panels show the first realization (E1). The interior pressure correlation is $0.9310$ for E1 and $0.9377$ for the mean of eight velocities (E8).}
\end{figure*}

\subsection{Reconstruction of \texorpdfstring{$48^3$}{48 cubed} isotropic turbulence}
\label{sec:indist}

In all six $48^3$ isotropic settings, averaging eight velocity fields reduced the velocity RMSE and increased the log-spectrum error relative to the first realization (Table~\ref{tab:indist}). At 1.56\% noiseless sampling, for example, the RMSE fell from $0.0612$ to $0.0531$, while the log-spectrum error rose from $0.514$ to $0.932$.

E8 gave the lowest velocity RMSE in each setting in Table~\ref{tab:indist}. At 1.56\% noiseless sampling, the corresponding values for RBF-IsoDivFree, Supervised-UNet3D and Masked DDIM were $0.0605$, $0.0612$ and $0.0781$. On the three orthogonal PIV planes, E8 gave a volume RMSE of $0.1488$ and a sensor RMSE of $0.0176$. Nearest-neighbor interpolation reproduced the noiseless measurements exactly. In both noisy settings, E8 gave the lowest RMSE against the clean reference velocities at the probes.

At 1.56\% and 0.5\% noiseless sampling, the log-spectrum errors of E1 ($0.514$ and $0.531$) were lower than those of RBF-IsoDivFree and Supervised-UNet3D.

The cost of E8 includes all eight realizations. At 1.56\% noiseless random sampling, E8 took 45.63~s on the RTX 4050, or 5.70~s per realization. Across the three noiseless random settings, mean times per 16-step realization ranged from $4.2$ to $5.7$~s, compared with about $14.4$~s for one 100-step run of the local Masked DDIM baseline. With three orthogonal PIV planes, the corresponding times were $20.07$~s and $14.43$~s.

Figure~\ref{fig:iso48} compares the reconstructed fields for 1.56\% sampling. In the three noiseless random-sensor settings, the masked DDIM baseline has relative divergence between $31.95\%$ and $39.62\%$. At $\sigma_{\rm obs}=0.6\,u'_{\rm DNS}$, it has relative divergence $54.62\%$ and $Q$-W1 of $1.164$ (Fig.~\ref{fig:uq_noise}). The velocity RMSE at this noise level is $0.0649$ for \textsc{UniTurbFlow} E8, $0.1071$ for Masked DDIM, and $0.0742$ for Supervised-UNet3D.

\subsection{Transfer to turbulent channel flow}
\label{sec:ood}

Table~\ref{tab:channel} and Fig.~\ref{fig:channel} show the reconstruction on the channel subvolume. The prior was trained on forced isotropic turbulence and applied here without retraining.

The working cube has isotropic spacing after resampling. The background branch fits a traceless linear field to the observations in this $32^3$ cube. The ensemble mean has the lowest velocity RMSE for the four channel settings. In the noisy setting its RMSE is $0.01082$, close to $0.01083$ for the supervised U-Net. Individual UniTurbFlow realizations give $E(k)$ errors of $0.463$, $0.537$, and $0.574$ in the three noiseless settings. The ensemble mean gives an $E(k)$ error of $0.233$ in the noisy setting, compared with $1.030$ for the supervised U-Net.

\subsection{Interior pressure and spatial uncertainty}
\label{sec:pressure_uq_res}

The middle rows of Figs.~\ref{fig:iso48} and \ref{fig:channel} compare the pressure obtained from the reconstructed velocities with the same DNS pressure prescribed on the subvolume faces. Voronoi-NN and Masked DDIM both leave appreciable discrete divergence. In the 1.56\% isotropic setting, the DDIM velocity gives an artificial region of high pressure and an interior correlation of $0.6906$. The corresponding correlation is $0.7436$ for the channel subvolume and falls to $0.2852$ for the isotropic subvolume at $\sigma_{\rm obs}=0.6\,u'_{\rm DNS}$.

\begin{figure*}[!tbp]
    \centering
    \includegraphics[width=\textwidth]{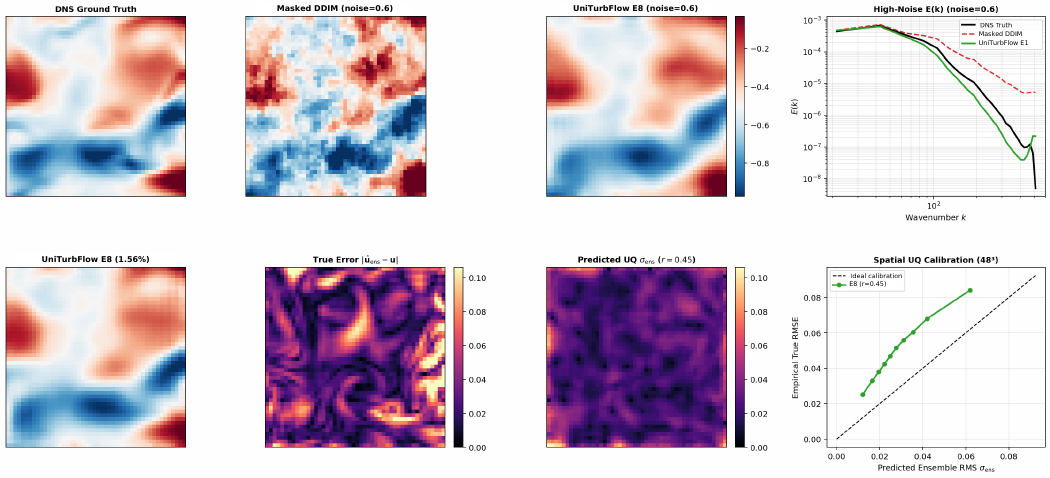}
    \caption{\label{fig:uq_noise}Reconstruction on the $48^3$ isotropic subvolume ($t_{\mathrm{idx}}=4600$). At 5.0\% sampling with $\sigma_{\rm obs}=0.6\,u'_{\rm DNS}$, the top row compares velocity slices from DNS, masked DDIM and the UniTurbFlow mean of eight realizations (E8). The green spectrum is for the first UniTurbFlow realization (E1). At 1.56\% noiseless sampling, the bottom row shows E8, its local error, the spread across eight realizations and binned error versus spread ($r=0.45$).}
\end{figure*}

With the specified boundary values, \textsc{UniTurbFlow} E8 has the highest interior pressure correlation among the reconstruction methods in each noiseless prototype setting. For the three isotropic random-sensor settings the correlations are $0.9976$, $0.9927$, and $0.9788$, decreasing to $0.9561$ for orthogonal PIV. On channel flow, the corresponding noiseless correlations are $0.9702$, $0.9377$, and $0.8895$. For the isotropic case at $\sigma_{\rm obs}=0.6\,u'_{\rm DNS}$, RBF-IsoDivFree has a higher pressure correlation ($0.9894$ versus $0.9867$), while the ensemble mean gives a lower velocity RMSE ($0.0649$ versus $0.0673$).

The boundary data alone give correlations of $0.9338$ on the $48^3$ isotropic subvolume and $0.8453$ on the $32^3$ channel subvolume. With gradients of the DNS velocity in the source, these rise to $0.9998$ and $0.9989$. At 1.56\% sampling on the two $128^3$ isotropic tests, replacing the zero source with the source from the ensemble-mean velocity increases the correlation from $0.8941$ to $0.9969$ at index 4600 and from $0.7707$ to $0.9915$ at 4900. At the same sampling fraction, the correlation rises from 0.6082 to 0.9033 on the near-wall channel cutout and from 0.8701 to 0.9806 on the $Re_\tau=5200$ channel cutout. On the transitional boundary-layer cutout the change is smaller (0.7276 to 0.7845). Supplementary Table~S3 gives both correlation and relative $L_2$ error for every test cutout with a pressure reference.

Across the seven noiseless settings, the spatial Pearson correlation between ensemble spread and velocity error ranges from $0.36$ to $0.66$. It ranges from $0.20$ to $0.42$ in the three noisy settings. In the isotropic example at 1.56\% noiseless sampling (Fig.~\ref{fig:uq_noise}), the binned error increases with ensemble spread. On the orthogonal PIV setting, spread is small near the measured planes and larger in the regions farthest from those planes. The empirical coverage of nominal 95\% intervals is $71.6\%\text{--}81.0\%$ in the noiseless settings and $51.8\%\text{--}64.5\%$ in the noisy settings. The intervals are therefore too narrow for the nominal coverage, even though the spread indicates where larger errors occur.

\subsection{Controlled ablations and ODE step count analysis}
\label{sec:ablations}

We varied the output representation and the training augmentation separately. \textbf{Unconstrained-FM} predicts velocity directly in place of the curl of a vector potential (\texttt{--no-curl-head}, 17.05M parameters). \textbf{Curl-FM (no $O_h$)} retains the curl head and omits octahedral augmentation (\texttt{--no-oh-aug}, 17.11M parameters). Both variants used the same 16 training cubes of size $32^3$ and the same 2000 AdamW steps as the full model, with batches of four, \texttt{bfloat16} mixed precision and cosine decay of the learning rate from $3\times10^{-4}$ to $10^{-5}$.

\begin{figure*}[!tbp]
    \centering
    \includegraphics[width=\textwidth]{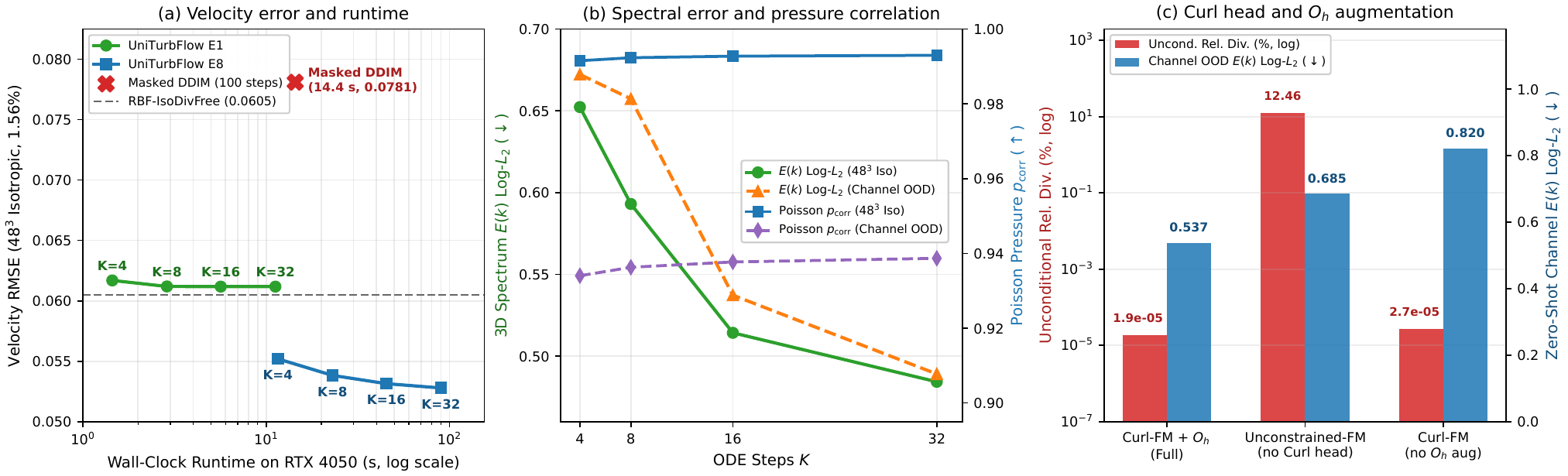}
    \caption{\label{fig:ablations}Ablations on the RTX 4050 at 1.56\% noiseless sampling. (a) Velocity RMSE and wall time for E1 and E8 at four ODE step counts on the $48^3$ isotropic subvolume. (b) Error in the spectrum of the first realization (E1) and interior pressure correlation from the mean of eight velocity fields (E8) on the isotropic and channel subvolumes. (c) Relative divergence in unconditional samples and spectral error in channel reconstructions for the curl and data augmentation ablations.}
\end{figure*}

We tested all three checkpoints on a $90^\circ$ rotation of the $32^3$ channel cube, transforming velocity as a polar vector and pressure as a scalar. For the full model we also varied the number of ODE steps, $K\in\{4,8,16,32\}$ (Table~\ref{tab:ablations} and Fig.~\ref{fig:ablations}).

\begin{table*}[!tbp]
\caption{\label{tab:ablations}Ablations on the RTX 4050. Panel (a) gives the effect of the discrete curl and $O_h$ augmentation after 2000 training steps. The unconditional metrics are averaged over eight realizations at $K=16$. At 1.56\% noiseless sampling, E1 is the first realization and E8 the mean of eight velocities. Panel (b) gives wall time, velocity error, spectral error and pressure correlation as the number of ODE steps varies. For UniTurbFlow in Tables~\ref{tab:indist}--\ref{tab:ablations}, time per draw is the elapsed time for eight draws divided by eight.}
\scriptsize
\setlength{\tabcolsep}{1.8pt}
\begin{ruledtabular}
\begin{tabular}{lcccccccc}
\multicolumn{9}{c}{\textbf{(a) Ablation of the curl and $O_h$ augmentation ($K=16$, 1.56\% noiseless sampling)}} \\
\hline
Variant & \shortstack{Uncond.\\$\mathrm{std}$} & \shortstack{Uncond.\\Rel.\ Div.} & \shortstack{Uncond.\\$E(k)$} & \shortstack{Iso48\\E8 RMSE} & \shortstack{Iso48\\$E(k)$ (E1)} & \shortstack{Iso48\\UQ $r$} & \shortstack{Ch.\\$E(k)$ (E1)} & \shortstack{Rot.\ Ch.\ E8\\RMSE ($p_{\mathrm{corr}}$)} \\
\hline
\textbf{Curl-FM + $O_h$ (Full)} & \textbf{0.936} & \textbf{0.00002\%} & \textbf{0.532} & 0.0531 & \textbf{0.514} & 0.450 & \textbf{0.537} & 0.0123 (0.9562) \\
Unconstrained-FM (no Curl)       & 0.927 & 12.46\% & 0.628 & \textbf{0.0522} & 0.526 & \textbf{0.455} & 0.685 & \textbf{0.0121} (\textbf{0.9575}) \\
Curl-FM (no $O_h$ aug)           & 0.712 & 0.00003\% & 1.098 & 0.0563 & 0.829 & 0.320 & 0.820 & 0.0130 (0.9453) \\
\hline
\multicolumn{9}{c}{\textbf{(b) Effect of the ODE step count (UniTurbFlow, 1.56\% noiseless sampling)}} \\
\hline
\shortstack{ODE\\Steps $K$} & \shortstack{Iso48 Time\\per draw / E8 (s)} & \shortstack{Iso48\\E1 RMSE} & \shortstack{Iso48\\E8 RMSE} & \shortstack{Iso48\\$E(k)$ (E1)} & \shortstack{Iso48\\$p_{\mathrm{corr}}$} & \shortstack{Ch.\ Time\\per draw (s)} & \shortstack{Ch.\\$E(k)$ (E1)} & \shortstack{Ch.\ E8\\RMSE ($p_{\mathrm{corr}}$)} \\
\hline
$K = 4$  & 1.45 / 11.58 & 0.0617 & 0.0552 & 0.652 & 0.9915 & 0.27 & 0.672 & 0.0138 (0.9340) \\
$K = 8$  & 2.88 / 23.01 & 0.0612 & 0.0538 & 0.593 & 0.9923 & 0.56 & 0.657 & 0.0137 (0.9363) \\
$K = 16$ & 5.66 / 45.25 & 0.0612 & 0.0531 & 0.514 & 0.9927 & 1.07 & 0.537 & 0.0136 (0.9377) \\
$K = 32$ & 11.24 / 89.89 & \textbf{0.0612} & \textbf{0.0528} & \textbf{0.484} & \textbf{0.9930} & 2.13 & \textbf{0.489} & \textbf{0.0135} (\textbf{0.9387}) \\
\end{tabular}
\end{ruledtabular}
\end{table*}

The ablations assess the curl parameterization, training augmentation, and number of ODE steps.

\paragraph{Effect of the discrete curl.} In unconditional generation, predicting velocity directly increases the divergence RMS from $1.13\times10^{-7}$ to $7.42\times10^{-2}$ and increases the spectral error from $0.532$ to $0.628$. In the guided tests both models use the same projection. The curl model gives lower spectral errors on the native channel subvolume ($0.537$ versus $0.685$) and its rotated counterpart ($0.557$ versus $0.669$). The unconstrained model gives slightly lower ensemble RMSE on the isotropic and rotated channel cases, which illustrates that the pointwise and spectral errors need not favor the same model.

\paragraph{Effect of augmentation by cube symmetries.} Without augmentation, the unconditional standard deviation drops from $0.936$ to $0.712$ and the spectral error rises from $0.532$ to $1.098$. In all three conditional ablation settings, removing augmentation increases the spectral error of individual realizations and the velocity RMSE of their mean. The ensemble RMSE increases from $0.0531$ to $0.0563$ on the isotropic subvolume, from $0.0136$ to $0.0140$ on the native channel subvolume, and from $0.0123$ to $0.0130$ on its rotated counterpart. Augmentation also increases the spatial correlation between ensemble spread and error in the isotropic and native channel settings.

\paragraph{Number of ODE steps.} At 1.56\% noiseless sampling on the isotropic subvolume, the mean of eight realizations at $K=4$ takes $11.58$~s and has RMSE $0.0552$. The local masked DDIM baseline takes $14.42$~s and has RMSE $0.0781$. Increasing $K$ from 4 to 16 reduces the spectral error from $0.652$ to $0.514$ on the isotropic subvolume and from $0.672$ to $0.537$ on channel flow. Increasing $K$ to 32 gives smaller additional spectral gains at approximately twice the wall time of 16 steps. We use $K=16$ for the main comparisons.

\subsection{High-\texorpdfstring{$Q$}{Q} regions on larger isotropic subvolumes}
\label{sec:step6_plan}

\begin{figure*}[!tbp]
    \centering
    \includegraphics[width=\textwidth]{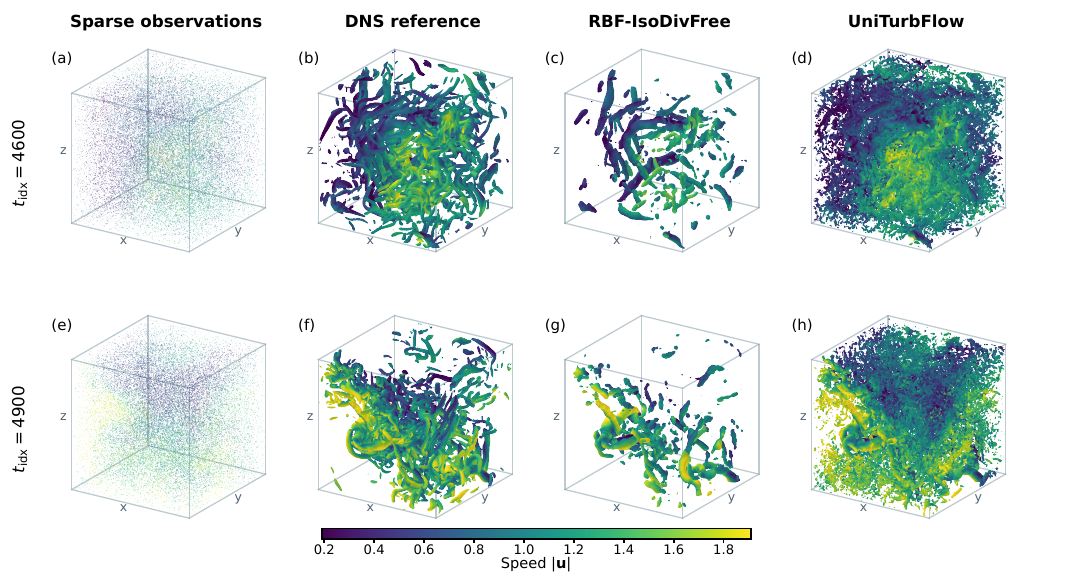}
    \caption{\label{fig:vortices128}Regions above the DNS 95th percentile of $Q$ from noiseless velocity observations on two held-out $128^3$ isotropic subvolumes. Panels (a,e) show the sensors, occupying $1/64$ of the grid. The other columns show the DNS reference (b,f), RBF-IsoDivFree (c,g), and one UniTurbFlow realization (d,h). In each row, the isosurface level is the 95th percentile of the DNS $Q$ field, fixed across all three fields ($Q=236.4$ at time index 4600 and $429.6$ at 4900). Color gives local speed on a common scale. Coordinates are normalized by the subvolume side length.}
\end{figure*}

For both reconstructions in Fig.~\ref{fig:vortices128} we used the final exponentially averaged weights of the 30.4-million-parameter Step~6 model described in Sec.~\ref{sec:datasets}. A $128^3$ grid requires $7^3=343$ overlapping $32^3$ tiles at stride 16. The two test subvolumes come from different spatial locations at database time indices 4600 and 4900. Each contains the same set of 32,768 randomly selected grid locations in local coordinates. We supplied all three noiseless velocity components at each location and used the same random seed for one 16-step realization per subvolume.

We first compare the sets of interior voxels with $Q$ strictly above the DNS 95th percentile. Their intersection divided by their union is 0.198 at time index 4600 and 0.208 at 4900 for UniTurbFlow, compared with 0.284 in both cases for RBF-IsoDivFree. At this threshold the individual realizations recover 40.1\% and 40.0\% of the DNS high-$Q$ voxels. Both contain small, disconnected isosurfaces around the larger structures visible in DNS [Fig.~\ref{fig:vortices128}(d,h)]. The reconstructed high-$Q$ volume fractions are 7.13\% and 6.59\%, compared with 5.00\% in DNS. Of the voxels identified by the model, only 28.1\% and 30.3\% lie above the DNS threshold. RBF-IsoDivFree captures a smaller fraction of the reference set (30.2\% and 30.8\%) and gives lower componentwise velocity RMSE on both subvolumes (0.0553 and 0.0749, compared with 0.0829 and 0.1097 for UniTurbFlow).

The Step~6 ensemble mean (E8) gives velocity RMSEs of 0.05532 and 0.07455 at indices 4600 and 4900, respectively. The projected RBF interpolant, which uses 48 neighbors at each query point, gives 0.05531 and 0.07487. The individual realizations have log-spectral errors of 1.215 and 1.034, compared with 1.140 and 1.261 for RBF. The ordering of spectral errors thus changes between the two snapshots even though RBF gives the lower single-field velocity error on both.

We also applied two additional thresholds to the saved fields as a post hoc sensitivity check (Table~\ref{tab:q_thresholds}). At both time indices, RBF gives greater overlap for the upper 10\% and 5\% of DNS voxels, whereas UniTurbFlow gives greater overlap for the upper 1\%. Even at the latter threshold, the model recovers only 22--24\% of the reference voxels. Each entry in the table uses one realization and one sensor layout per subvolume.

We then fixed the DNS 99th percentile as the primary threshold and evaluated the same weights on eight new layouts of 32\,768 random probes. Two layouts were drawn on each of the original subvolumes and on each of two additional subvolumes at indices 4200 and 4750 (Supplementary Fig.~S1). The two additional subvolumes are spatially disjoint from each other, the sixteen training subvolumes and the two in Fig.~\ref{fig:vortices128}. For each layout we averaged the IoUs of two individual draws and compared this average with projected RBF on the same measurements.

The ordering reversed on every layout when we changed how the predicted region was selected. With the DNS threshold applied to both fields, mean IoU across the eight layouts was 0.178 for \textsc{UniTurbFlow} and 0.133 for projected RBF. When we selected as many of the highest-ranked voxels in each prediction as exceeded the DNS threshold in the reference, the corresponding IoUs were 0.191 and 0.336 (Supplementary Table~S2). The reversal arose mainly because the overlap of the interpolated field increased at equal volume. A low fixed-threshold overlap can therefore coexist with a good spatial ranking.

At the lower DNS 95th percentile, projected RBF had higher fixed-threshold IoU on all eight layouts. We also examined the ten largest face-connected DNS regions wholly inside the analysis grid at this threshold. For each we took the best overlap with any predicted region and then the median over the ten regions. Averaged across layouts and draws, these medians favored projected RBF at index 4200 (0.252 versus 0.213) and \textsc{UniTurbFlow} at 4750 (0.223 versus 0.192). This diagnostic allows a predicted region to match more than one reference region.

\begin{table}[!tbp]
\caption{\label{tab:q_thresholds}Overlap of high-$Q$ voxels on the two $128^3$ subvolumes in Fig.~\ref{fig:vortices128}. The percentile is taken over the $126^3$ interior DNS voxels of each subvolume. Both fields use the strict inequality $Q>q_*$. Recall is the percentage of reference voxels recovered. IoU is intersection over union.}
\centering
\begin{tabular}{rr r r r r}
\toprule
 & DNS & \multicolumn{2}{c}{Recall (\%)} & \multicolumn{2}{c}{IoU} \\
\cmidrule(lr){3-4}\cmidrule(lr){5-6}
Index & percentile & RBF & Model & RBF & Model \\
\midrule
4600 & 90 & 40.2 & 45.6 & 0.363 & 0.221 \\
     & 95 & 30.2 & 40.1 & 0.284 & 0.198 \\
     & 99 & 10.4 & 23.8 & 0.103 & 0.164 \\
4900 & 90 & 44.3 & 47.5 & 0.384 & 0.226 \\
     & 95 & 30.8 & 40.0 & 0.284 & 0.208 \\
     & 99 & 12.4 & 22.2 & 0.121 & 0.173 \\
\bottomrule
\end{tabular}
\end{table}

\begin{table}[!tbp]
\caption{\label{tab:astra_controls}Reconstructions from the same
$1/64$ sample within each subvolume. We recomputed full-volume and
off-probe RMSE and both high-$Q$ overlaps from saved velocity fields.
The IoUs use the 99th percentile of $Q$ for each field (eq) or the DNS threshold for both (fix). Step~6 denotes the single realization shown in Fig.~\ref{fig:vortices128}, rescored here with the inclusive 99th-percentile cutoff.}
\centering
\small
\setlength{\tabcolsep}{3pt}
\begin{tabular}{lrrrr}
\toprule
Method & $R$ & $R_{\rm off}$ & $\mathrm{IoU}_{\rm eq}$ & $\mathrm{IoU}_{\rm fix}$ \\
\midrule
\multicolumn{5}{l}{DNS index 4600} \\
IDW & 0.07403 & 0.07461 & 0.21535 & 0.06073 \\
Projected RBF & 0.05531 & 0.05568 & 0.35473 & 0.10285 \\
Step~6 & 0.08290 & 0.08348 & 0.17847 & 0.16416 \\
\midrule
\multicolumn{5}{l}{DNS index 4900} \\
IDW & 0.09883 & 0.09962 & 0.19470 & 0.06232 \\
Projected RBF & 0.07487 & 0.07538 & 0.31101 & 0.12121 \\
Step~6 & 0.10968 & 0.11044 & 0.19548 & 0.17255 \\
\bottomrule
\end{tabular}
\end{table}

\subsection{Pointwise error and the location of high-\texorpdfstring{$Q$}{Q} regions}
\label{sec:controls}

IDW reproduced every measured velocity, yet projected RBF gave
lower errors at unmeasured nodes and greater equal-volume overlap
with the DNS in both subvolumes (Table~\ref{tab:astra_controls}).
The Step~6 realization gave the largest fixed-threshold overlap
of these three fields in each case, despite having the largest
velocity RMSE.

The IDW field at index 4900 also illustrates why a power spectrum alone gives an incomplete test of reconstruction. In shells 49--64 its power was close to the DNS value ($r=1.05546$), but its normalized inner product with DNS was only $\rho=0.01014$. The relative error $e=1.42640$ exceeded that of setting all coefficients in this band to zero. Projected RBF retained 7.49\% of the DNS power and also showed weak alignment ($\rho=0.02401$). Its lower error of 1.03043 largely reflects attenuation of these modes [Eq.~(\ref{eq:banderror})].

\subsection{Effect of the learned drift at fixed observations}
The fitted background and the measurement correction can both contribute to the location of high-$Q$ regions. To separate the effect of the learned drift, we ran the Step~6 model twice per layout on three additional native-grid $128^3$ blocks (indices 3540, 3660 and 3780), once with the drift enabled and once with the drift set to zero. Both runs started from zero fluctuations and used the same 16 Euler steps, background, normalization, guidance, projection and final processing.

Each block had three layouts, each with 32\,768 random probes and 4096 additional probes selected for their distance from the original probes. We excluded the original probes, all candidate sites for the added probes, their axial neighbors and the outer boundary from the spatial comparison. We computed the DNS 99th percentile of $Q$ within the remaining region. We then retained the highest-ranked nodes by predicted $Q$ in that same region, matching the number of DNS nodes above the threshold.

Enabling the drift increased equal-volume IoU from 0.3585 to 0.4172, averaging first over layouts and then equally over blocks. The gains were 6.07, 5.25 and 6.30 percentage points at indices 3540, 3660 and 3780, respectively. In the first layout at index 3540, the number of correctly located high-$Q$ nodes rose from 7861 to 8867 at the same selected volume (Fig.~\ref{fig:driftnew}).

Velocity RMSE in the evaluation region fell by 17.07\%. At the probes, the error increased on every layout, as did the full-field log-spectrum error. The mean errors increased by 7.25\% and 28.88\%, respectively. With the drift enabled, the reconstructed velocity retained only 1.23\% of DNS power in shells 33--64. These comparisons used a deterministic initial condition and differed from Table~\ref{tab:astra_controls} in both sampling density and evaluation region.

\begin{figure*}[!t]
    \centering
    \includegraphics[width=\textwidth]{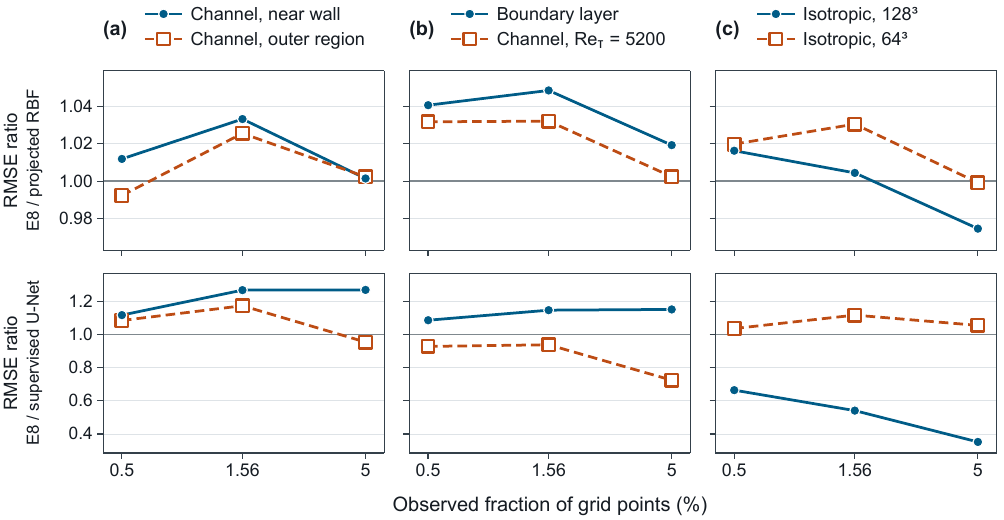}
    \caption{\label{fig:transfer}Full-volume velocity RMSE of the Step~6 mean of eight velocity fields (E8) divided by that of projected RBF interpolation (top) or the supervised U-Net (bottom) using the same noiseless random probes. Ratios below one favor E8. The vertical scales differ between rows. The logarithmic axis marks the three sampled fractions, with $1/64$ labeled 1.56\%. Both channel cutouts in (a) have $Re_\tau\simeq1000$. The isotropic cutouts in (c) share a time and origin and use strides of two and four, respectively. In Supplementary Table~S1, E8 had lower RMSE than RBF on five of six three-plane layouts and none of the six noisy random layouts.}
\end{figure*}

\subsection{Sampling density, transfer and cost of the larger prior}
\label{sec:scale_eval}

We evaluated the Step~6 model in 46 observation settings. Eight use four noiseless sampling densities (0.1\%, 0.5\%, 1.56\% and 5\%) on each of the two $128^3$ isotropic subvolumes. Eight more use index 4600 with four structured layouts or four noise amplitudes. The layouts comprise three orthogonal planes, parallel planes, short tracks traced through the frozen velocity field, and one face of the isotropic subvolume with additional random probes. The remaining 30 settings apply five observation patterns to each of six cutouts from channel flow, a transitional boundary layer and higher-Reynolds-number isotropic turbulence. The two cutouts of the $4096^3$ isotropic dataset share a time and origin and use strides of 2 and 4 for the $128^3$ and $64^3$ grids, respectively.

Supplementary Table~S1 gives sensor counts and velocity RMSEs. Each method received the same observations within a setting. For more than 5000 sensors, the projected RBF fit used the 48 nearest sensors at each query point. RBF cases with more than 15,000 sensors use the same solver on a local workstation. Repeating one clean and one noisy $64^3$ case on that workstation reproduced the original velocity RMSEs to nine decimal places.

\begin{table}[!tbp]
\caption{\label{tab:settings}Number of Step~6 settings with lower full-volume velocity RMSE than the indicated baseline, divided by the number tested. The columns compare the first realization (E1) and the mean of eight velocity fields (E8) with projected RBF and the supervised U-Net on the same measurements. Settings share DNS fields and are counted once each (Supplementary Table~S1).}
\centering
\small
\setlength{\tabcolsep}{3pt}
\begin{tabular}{@{}lrrrr@{}}
\toprule
 & \multicolumn{2}{c}{Projected RBF} & \multicolumn{2}{c}{Supervised U-Net}\\
\cmidrule(lr){2-3}\cmidrule(lr){4-5}
Settings & E1 & E8 & E1 & E8\\
\midrule
Clean random & 0/8 & 4/8 & 8/8 & 8/8\\
Layout or noise & 3/8 & 7/8 & 8/8 & 8/8\\
Transfer & 1/30 & 8/30 & 5/30 & 15/30\\
\midrule
All settings & 4/46 & 19/46 & 21/46 & 31/46\\
\bottomrule
\end{tabular}
\end{table}

The comparison depends on both the baseline and the number of draws (Table~\ref{tab:settings}). E1 had lower RMSE than projected RBF in four of the 46 settings. Averaging eight velocity fields (E8) raised this count to 19. Against the supervised U-Net the corresponding counts were 21 and 31. These counts give small and large differences equal weight. The settings are not independent flow realizations.

At 5\% noiseless random sampling, the eight-member mean reduced velocity RMSE relative to projected RBF by 3.35\% at index 4600 and 3.25\% at 4900. At 0.5\% sampling, the mean had 1.23\% and 1.68\% higher errors than RBF, respectively. At both 1.56\% and 0.1\%, the ordering differed between the two subvolumes. On the four structured layouts at index 4600, the mean had lower error than RBF in every case. With 5\% random probes on the same subvolume, increasing the noise standard deviation from $0.1\,u'_{\rm DNS}$ to $1.0\,u'_{\rm DNS}$ increased the ensemble-mean error from 0.0386 to 0.0998. At those two noise levels, RBF gave errors of 0.0368 and 0.1540. The reconstruction used the noise level supplied when generating the observations.

Figure~\ref{fig:transfer} shows the 18 noiseless random settings. Supplementary Table~S1 also includes six noisy random settings and six three-plane layouts. With noiseless random measurements at $1/64$ of the nodes, projected RBF gave lower RMSE than E8 on all six cutouts. On the near-wall channel cutout at this density, RMSE was 0.02039 for the supervised U-Net, 0.02504 for projected RBF and 0.02588 for the mean. On the $128^3$ cutout of \texttt{isotropic4096}, for example, RMSE was 0.31163 for the supervised U-Net, 0.16863 for the mean and 0.16788 for projected RBF. Projected interpolation achieved a similar reduction in error relative to the supervised network on this cutout. Across the four random sampling protocols the mean improved on projected RBF in three of 24 settings. With measurements on three orthogonal planes it did so on five of six cutouts, the exception being the transitional boundary layer. Probe counts differed between protocols, and only the random protocols included a noisy setting. These comparisons cannot isolate the effect of sensor geometry.

\paragraph{Discrete curl and biharmonic guidance.}
For eight unconditional $32^3$ samples without a final projection, relative divergence was $1.36\times10^{-7}$ for the curl prior and $3.35\times10^{-2}$ for the soft-penalty velocity prior. On the $128^3$ index-4600 field with 104,858 noiseless sensors, changing the correction from a Laplacian to a biharmonic penalty reduced single-realization velocity RMSE from 0.0750 to 0.0527. At 1.56\% sampling, replacing the fitted linear background with a biharmonic background reduced RMSE from 0.1625 to 0.0829 on the same subvolume. With the same change of background on the $64^3$ near-wall channel cutout, RMSE fell from 0.03802 to 0.03388 and the log-spectrum error from 0.589 to 0.424. Within each pair we fixed the probes and the initial noise for one 16-step reconstruction.

The training-stride comparison was less favorable. The unit-stride model gave lower ensemble RMSE than the multistride model on all three tested transfer cutouts at 1.56\%. The unit-stride model also gave lower log-spectrum error for E1 on each of these cutouts. For example, the error was 0.382 versus 0.424 on the near-wall channel cutout. Its training set included the 12 source volumes available at unit stride, while the multistride model used all 16. The comparison therefore changes both stride and source selection.

The discrete curl identity applies to the local drift. On the eight $128^3$ tests with noiseless random sensors, the final ensemble-mean field had interior relative divergence of $0.038\%$ to $0.489\%$ on the native grid. With observations on three orthogonal planes at index 4600, the corresponding value was $0.992\%$. These residuals were measured after tiling, guidance and the finite-iteration projection.

\paragraph{Sampling cost and interval coverage.}
On the RTX 5090 at 1.56\% noiseless sampling, one 16-step reconstruction took 2.44~s and peaked at 2.43~GiB of allocated GPU memory on $64^3$. A 32-step implementation of diffusion posterior sampling (DPS)\cite{chung2023dps} using the same trained prior took 10.21~s and 10.49~GiB. At $128^3$, the 16-step reconstruction took 19.46~s and 3.19~GiB. The DPS run exhausted device memory. These measurements compare the two implemented samplers with their stated step counts.

We also varied ensemble size at fixed noiseless $1/64$ sampling on two $64^3$ cutouts. We averaged the first 1, 4, 8, 16 and 32 draws from a separate sequence on each cutout. On the near-wall channel cutout, velocity RMSE fell from 0.03357 for one draw to 0.02588 for eight and 0.02482 for 32. Unscaled coverage of nominal 95\% componentwise intervals rose from 89.6\% for eight draws to 92.2\% for 32.

On the isotropic validation cutout we fitted one multiplier for the componentwise sample standard deviations. We divided the 95th percentile of absolute errors of the 32-member mean, normalized by the corresponding sample standard deviations, by 1.96. The fitted multiplier of 0.977 reduced coverage on the channel cutout from 92.2\% to 91.8\%. Calibration on the isotropic field therefore left the channel intervals too narrow.

\subsection{Ensemble size, velocity error and spectral power}
\label{sec:astra_r1}

\begin{figure*}[t]
\centering
\includegraphics[width=\textwidth]{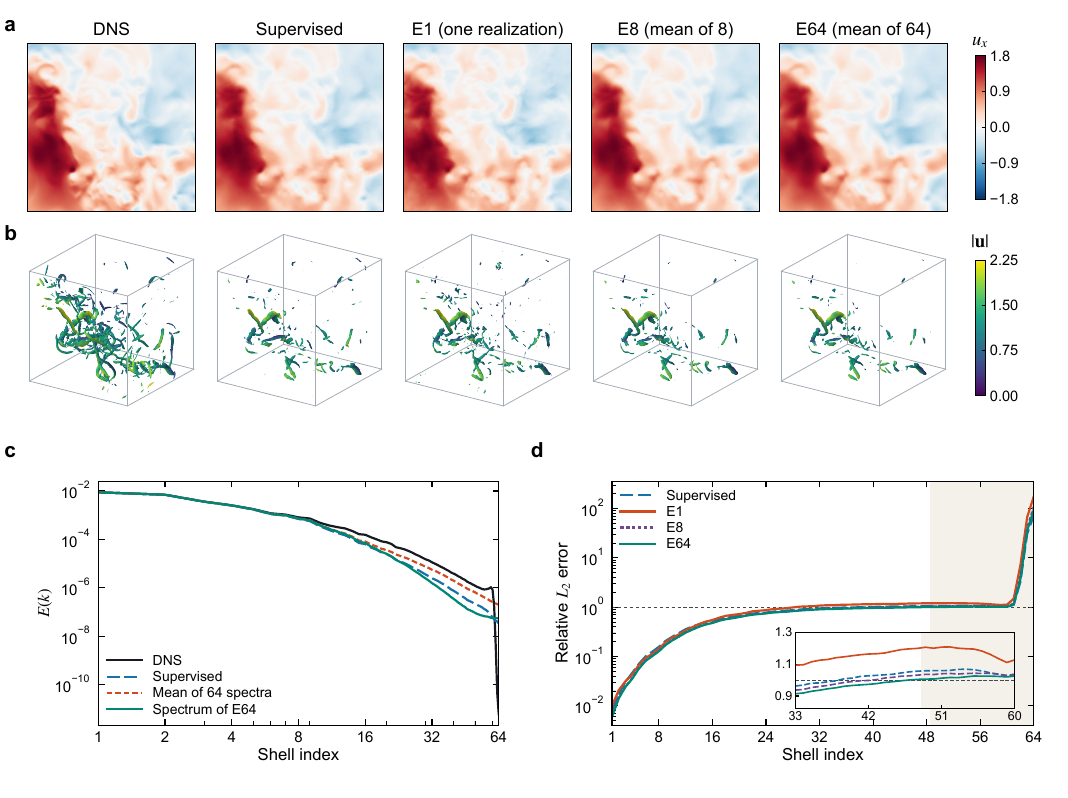}
\caption{Reconstruction from one set of noiseless, three-component
measurements in a $128^3$ subvolume at DNS index 4900 (R1).
(a) The $x$ component of velocity, $u_x$, on a common $xy$ plane
at zero-based $z$ index 64. From left to right, (a) and (b) show
DNS, the supervised U-Net, a single UniTurbFlow realization (E1) and the mean velocities of eight (E8) and 64 (E64) realizations.
(b) Isosurfaces at the DNS 99th percentile of $Q$ ($1474.709$),
colored by speed and viewed from the same direction. For E8 and E64
we compute $Q$ from the mean velocity.
(c) Hann-windowed kinetic energy spectra of the DNS and supervised
estimate, the arithmetic mean of the 64 individual spectra and the
spectrum of E64.
(d) Relative $L_2$ velocity error in each Fourier shell with respect
to the DNS, on a logarithmic vertical scale. The horizontal dashed
line marks the error of a zero prediction. Shading denotes shells
49--64. The inset enlarges shells 33--60 on a linear scale.}
\label{fig:astra_r1_t4900}
\end{figure*}

We next examined the effect of averaging velocity fields from the conditional bridge (R1, Sec.~\ref{sec:bridge}). We returned to the $128^3$ block at index 4900 and the same 32\,768 noiseless probes used in the lower half of Table~\ref{tab:astra_controls}. The four reconstructions in Fig.~\ref{fig:astra_r1_t4900}(a) share the large-scale pattern of $u_x$. The extent of the high-$Q$ regions in panel (b) changes visibly as more velocity fields enter the mean.

\begin{table}[!tbp]
\caption{\label{tab:r1}Conditional bridge experiment at index 4900. All rows use the same 32\,768 probes. E1 is the first realization. For E8 and E64 we average the first eight and all 64 velocity fields, respectively, before computing $Q$. The two IoUs and average precision (AP) refer to the DNS 99th percentile.}
\centering
\small
\setlength{\tabcolsep}{3pt}
\begin{tabular}{lrrrrr}
\toprule
Field & $R$ & $R_{\rm off}$ & $\mathrm{IoU}_{\rm eq}$ & $\mathrm{IoU}_{\rm fix}$ & AP \\
\midrule
Supervised & 0.06019 & 0.06059 & 0.39586 & 0.26553 & 0.59800 \\
E1  & 0.06705 & 0.06756 & 0.34966 & 0.27905 & 0.51272 \\
E8  & 0.05656 & 0.05699 & 0.42774 & 0.28375 & 0.63351 \\
E64 & 0.05517 & 0.05559 & 0.43660 & 0.27862 & 0.64501 \\
\bottomrule
\end{tabular}
\end{table}

On this layout, the full-volume velocity RMSE was 0.06019 for the supervised U-Net, 0.06705 for E1 and 0.05656 for E8 (Table~\ref{tab:r1}). E1 also gave lower equal-volume IoU and higher fixed-threshold IoU than the supervised estimate. E8 improved both overlaps and reduced off-probe RMSE relative to that estimate. E8 thus reduced full-volume RMSE by 6.0\% relative to the supervised estimate. Generating the eight realizations sequentially took 318.83~s, about 173 times the 1.85~s required by the U-Net. The training budgets also differed.

Extending the mean from eight to 64 realizations reduced full-volume RMSE by a further 2.45\% and increased inference time to 2547.84~s. At equal volume, IoU rose from 0.42774 to 0.43660. At the fixed DNS threshold in Fig.~\ref{fig:astra_r1_t4900}(b), IoU fell from 0.28375 to 0.27862. The number of interior nodes reaching this threshold fell from 6951 in E8 to 6682 in E64, compared with 20\,004 in DNS.

Figure~\ref{fig:astra_r1_t4900}(c) compares the mean of 64 spectra with the spectrum of the mean velocity.
The gap between them measures cancellation across realizations.
In shells 49--64 the individual fields contained, on average,
51.52\% of the DNS power. E64 retained 9.03\%. From E8 to E64,
the power ratio fell from 0.13842 to 0.09034, while the real
inner product divided by DNS power, $c=\sqrt{r}\,\rho$, changed
only from 0.018518 to 0.018584. The corresponding $\rho$ rose from 0.04977 to 0.06183. The relative $L_2$ errors in this
band were 1.05839 for the supervised estimate, 1.04947 for E8 and
1.02624 for E64. Since the squared error is $1+r-2c$, the reduction
from E8 to E64 mainly reflects lower predicted power. All three
errors exceeded that of a zero prediction. The steep rise in Fig.~\ref{fig:astra_r1_t4900}(d) in shells 62--64 is sensitive to normalization. The DNS shell energy falls from $4.31\times10^{-9}$ to $6.04\times10^{-12}$ over these shells, so even small absolute discrepancies can give large relative errors.

We divided the 64 realizations into eight disjoint groups of eight consecutive seeds. The first group gives E8. Across the eight mean velocity fields, RMSE
ranged from 0.05653 to 0.05675 and equal-volume IoU from 0.42069
to 0.42774. E64 improved on every group by both measures, while
its fixed-threshold IoU lay within the group range of
0.27382--0.28419. These ranges describe sampling variability for
one subvolume, one probe layout and one pair of trained networks.

\subsection{Velocity error and detection of high-\texorpdfstring{$Q$}{Q} regions}

A reconstruction can cover a large fraction of the high-$Q$ voxels in a few regions yet miss many smaller regions. To assess the accuracy of E8 in locating individual structures, we returned to the $128^3$ subvolume at index 4900. All estimates in Table~\ref{tab:matchednew} used the same 32\,768 noiseless three-component readings. This comparison expands the set of estimators on a previously examined field. Training and inference costs differ across methods.

\begin{table*}[!tbp]
\caption{\label{tab:matchednew}Comparisons at DNS index 4900 with the same 32\,768 three-component probes. RMSE uses all velocities in the $128^3$ cube. The relative error $e_{\omega}$ uses vorticity magnitude on the $126^3$ interior. Fixed IoU, equal-volume IoU and average precision (AP) refer to voxels. At the fixed DNS threshold there are 109 reference regions. The Matches column lists matched pairs out of all qualifying predicted regions. The final columns give the relative velocity error and normalized inner product for shells 49--58. Bold values mark the best score for each metric within this table. For each generative model, E1 is the first realization and E8 the mean of eight velocity fields. The local adaptations use the 12 native training blocks. R1 and its supervised control also use four coarser blocks. Training budgets differ. Gen4Turb-local is a short pilot (2048 updates).}
\centering\footnotesize
\setlength{\tabcolsep}{3.6pt}
\begin{tabular}{@{}lrrrrrcrrr@{}}
\toprule
 & \multicolumn{2}{c}{Field errors} & \multicolumn{3}{c}{High-$Q$ voxels} & \multicolumn{2}{c}{Regions} & \multicolumn{2}{c}{Shells 49--58} \\
\cmidrule(lr){2-3}\cmidrule(lr){4-6}\cmidrule(lr){7-8}\cmidrule(lr){9-10}
Method & RMSE & $e_\omega$ & Fixed & Equal & AP & Matches & $F_1$ & $e$ & $\rho$\\
\midrule
Nearest neighbor & 0.12929 & 0.8735 & 0.0887 & 0.0849 & 0.0788 & 8 of 85 & 0.0825 & 5.0540 & 0.0024 \\
IDW, $p=1$ & 0.10542 & 0.5645 & 0.0445 & 0.1625 & 0.2060 & 0 of 7 & 0.0000 & 1.5632 & 0.0093 \\
IDW, $p=2$ & 0.09883 & 0.5255 & 0.0623 & 0.1947 & 0.2553 & 2 of 12 & 0.0331 & 1.3366 & 0.0113 \\
Gappy POD & 0.49719 & 0.7823 & 0.0000 & 0.0051 & 0.0097 & 0 of 0 & 0.0000 & 1.0461 & 0.0082 \\
Linear stochastic estimation & 0.49310 & 0.7752 & 0.0000 & 0.0042 & 0.0095 & 0 of 1 & 0.0000 & 1.0457 & 0.0083 \\
Projected RBF & 0.07487 & 0.4607 & 0.1212 & 0.3110 & 0.4696 & 4 of 11 & 0.0667 & \textbf{1.0233} & 0.0268 \\
\addlinespace[3pt]
Senseiver-local & 0.08963 & 0.4994 & 0.0790 & 0.2262 & 0.3226 & 3 of 10 & 0.0504 & 1.1127 & -0.0010 \\
\addlinespace[3pt]
Gen4Turb-local, E1 & 0.66083 & 2.9694 & 0.0092 & 0.0055 & 0.0100 & 0 of 132 & 0.0000 & 20.0258 & -0.0040 \\
Gen4Turb-local, E8 & 0.56552 & 0.9247 & 0.0003 & 0.0051 & 0.0100 & 0 of 0 & 0.0000 & 7.1442 & -0.0018 \\
\addlinespace[3pt]
Supervised U-Net & 0.06019 & 0.3789 & 0.2655 & 0.3959 & 0.5980 & 23 of 50 & 0.2893 & 1.0579 & 0.0512 \\
UniTurbFlow, E1 & 0.06705 & 0.4063 & 0.2790 & 0.3497 & 0.5127 & 26 of 57 & \textbf{0.3133} & 1.1909 & 0.0311 \\
UniTurbFlow, E8 & \textbf{0.05656} & \textbf{0.3617} & \textbf{0.2838} & \textbf{0.4277} & \textbf{0.6335} & 19 of 42 & 0.2517 & 1.0395 & \textbf{0.0589} \\
\bottomrule
\end{tabular}
\end{table*}

\paragraph{Comparisons at fixed observations.}
FlowReconBench~\cite{tricard2026flowreconbench} distinguishes reconstruction of sparsely sampled components from inference of entirely unobserved quantities. Here every probe measures all three velocity components. We implemented its nearest-neighbor and inverse-distance controls using nonperiodic Euclidean distances. The nearest-neighbor estimate gave a velocity RMSE of 0.12929. Weighting the eight nearest probes by $d^{-p}$ gave 0.10542 for the benchmark exponent $p=1$ and 0.09883 for $p=2$. Both rules reproduce the observations at zero distance. The projected RBF estimate, fitted locally with 48 neighbors before projection, gave 0.07487.

For gappy proper orthogonal decomposition and linear stochastic estimation we aligned the twelve native-grid training blocks in local coordinates, subtracted the sample mean field and fitted all three components jointly. We held out both blocks at each of six training times in turn, using the test probe indices on the training fields. Minimizing validation field error selected eight modes, the largest rank considered, and a ridge penalty of $10^{-4}$ times the mean diagonal of the centered sensor Gram matrix, respectively. After refitting on all twelve blocks, both errors exceeded 0.49. The centered training fields span at most eleven directions, which limits what these global linear estimates can represent.

We also adapted Senseiver~\cite{santos2023senseiver} to local patches from the same twelve blocks. The encoder received 64 random probes per $16^3$ patch. We removed the component means at the probes and divided by the pooled fluctuation RMS there. We trained for 4096 Adam updates at a learning rate of $10^{-3}$ with 16 patches per batch and 256 query points per patch. At inference we used all probes in each patch, restored physical units and blended predictions at stride eight with separable Hann weights. This local model gave an RMSE of 0.08963.

For Gen4Turb-local we retrained the conditional diffusion model of Oommen et al.~\cite{oommen2026learning} on the same twelve blocks. We scaled each velocity component to $[0,1]$ using training extrema. We set the data scale for diffusion preconditioning to the standard deviation of these scaled training velocities. The model maps the targets to $[-1,1]$ internally and keeps conditioning values in $[0,1]$. Each $32^3$ patch supplied 512 random three-component observations and their mask. Training used 2048 Adam updates with four patches per batch. The stochastic sampler operates on the full $128^3$ grid with 32 noise levels and 63 network evaluations per draw. As in R1, E1 uses seed 42 and E8 averages velocities from seeds 42--49 before we compute $Q$ and spectra. Neither external model applies projection or replaces predictions at probes.

At index 4900, Gen4Turb-local gave a velocity RMSE of 0.66083 for E1 and 0.56552 for E8 (0.56495 at the probes and 0.56553 elsewhere). The mean reproduced the measurements poorly in this pilot, and differences in training data and computational cost preclude a general ranking of the models.

\begin{figure*}[t]
\centering
\includegraphics[width=\textwidth]{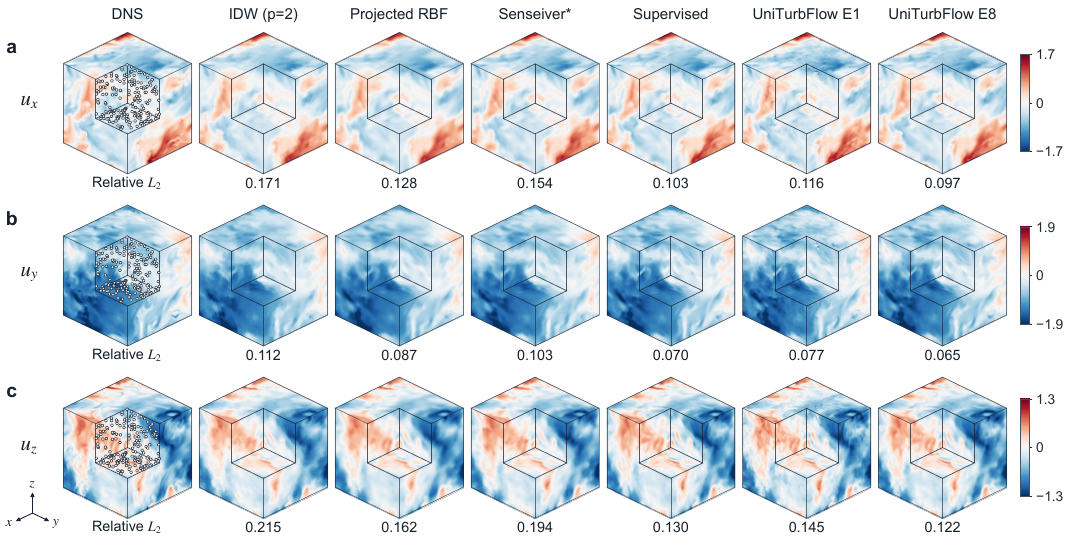}
\caption{Three-component velocity reconstruction at DNS index 4900.
All estimates use the same 32\,768 noiseless probes, each measuring
(a) $u_x$, (b) $u_y$ and (c) $u_z$.
Removing the near octant of the $128^3$ cube exposes parts of the three
coordinate planes at grid index 64 (zero-based). Circles mark the
197 probes on these exposed planes. Colors show velocity in DNS units
on a common scale within each row. IDW weights the eight nearest
probes by inverse squared distance. Senseiver* denotes our local adaptation
to overlapping $16^3$ windows. The last two columns show UniTurbFlow
for a single realization (E1) and the mean of eight velocity fields (E8).
Numbers give the relative $L_2$ error of each component over the entire
cube, including the hidden octant and the probe sites.}
\label{fig:cutawaynew}
\end{figure*}

\begin{figure*}[t]
\centering
\includegraphics[width=\textwidth]{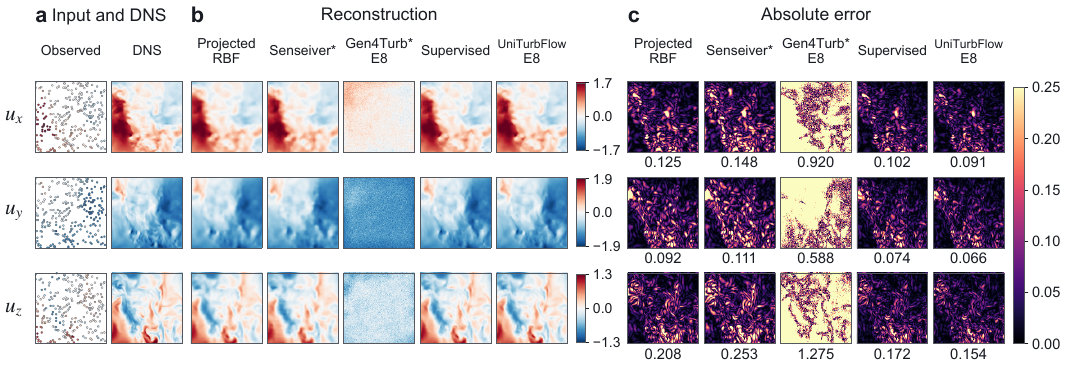}
\caption{\textbf{Velocity reconstruction and absolute error on a common plane.}
\textbf{a}, Measurements at the 281 probes on the $xy$ plane at zero-based $z$ index 64 and the DNS fields (DNS index 4900).
\textbf{b}, Reconstructions from all 32\,768 noiseless three-component probes in the $128^3$ block. Asterisks mark local adaptations. For Gen4Turb* and UniTurbFlow, E8 denotes the mean of eight velocity fields. Blue and red denote negative and positive velocities, with limits of $\pm1.7$, $\pm1.9$ and $\pm1.3$ for $u_x$, $u_y$ and $u_z$.
\textbf{c}, Absolute errors (dark to light, 0 to 0.25). Numbers give relative $L_2$ errors for each component on the entire $128^2$ plane, including measured nodes. Errors above 0.25 share the lightest shade. The reported norms use all values.}
\label{fig:absnew}
\end{figure*}

\paragraph{From velocity to velocity gradients.}
Of the three velocity components in Fig.~\ref{fig:cutawaynew}, $u_z$ had the largest full-volume relative $L_2$ error for every estimate shown. For this component the error was 0.130 for the supervised U-Net and 0.122 for E8. The difference was larger on the central $x$--$y$ plane, where the corresponding errors were 0.172 and 0.154. Figure~\ref{fig:absnew} separates observed values from absolute errors, following the presentation of sparse PDE reconstruction in the PISD study~\cite{gallon2026pisd}. Across all components, E8 reduced full-volume RMSE by 6.04\% relative to the supervised estimate, from 0.06019 to 0.05656. The reduction away from probes was 5.94\%.

Kong et al.~\cite{kong2026highfidelity} used orthogonal sections to examine vorticity reconstructed from box-filtered velocities. We apply the same diagnostic to scattered observations in Fig.~\ref{fig:orthonew}. We differentiated the three-dimensional velocity before taking sections. The signed residuals show where the reconstruction underestimates or overestimates vorticity magnitude. Over the $126^3$ interior, the relative $L_2$ error in this magnitude was 0.406 for E1, 0.379 for the supervised estimate and 0.362 for E8.

\paragraph{Voxel overlap and object counts.}
For UniTurbFlow E8 we averaged velocities from seeds 42--49 before computing $Q$. Relative to the supervised estimate, E8 increased equal-volume IoU from 0.39586 to 0.42774 and fixed-threshold IoU from 0.26553 to 0.28375. Average precision rose from 0.59800 to 0.63351.

The ordering changed when each elongated region counted once. At the fixed DNS 99th percentile we retained 26-connected components with at least 16 nodes that cleared the interior boundary and met the elongation criterion in Appendix~\ref{sec:astra_e8_protocol}. We maximized the number of one-to-one matches with IoU at least 0.1. Of 109 DNS regions, E8 matched 19 with 42 predictions. E1 matched 26 with 57 predictions and the supervised estimate matched 23 with 50. Object $F_1$ was therefore lower for E8 (0.252) than for either E1 (0.313) or the supervised estimate (0.289). The three estimates had similar object precision, about 45--46\%. The difference lay chiefly in recall.

\begin{figure*}[t]
\centering
\includegraphics[width=\textwidth]{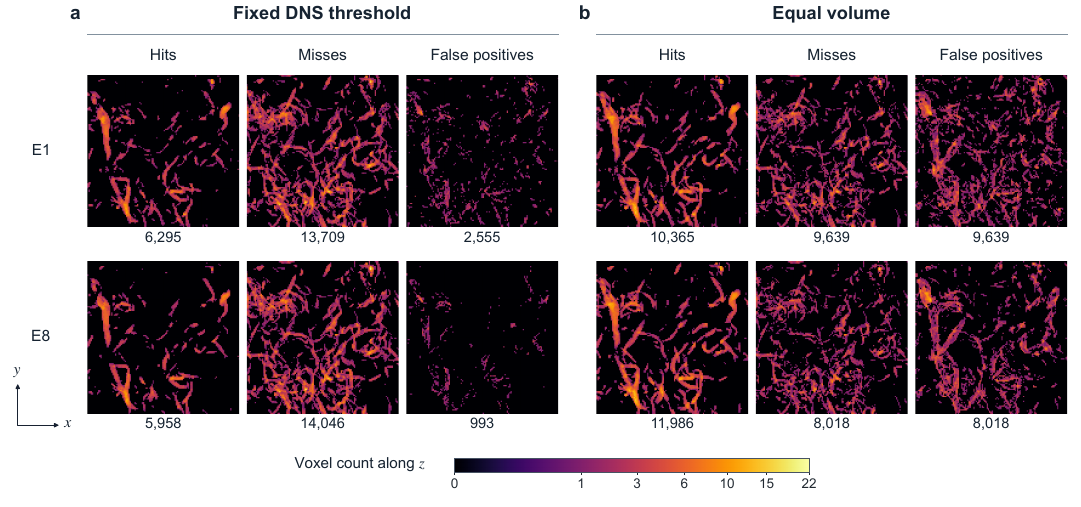}
\caption{Spatial overlap of high-$Q$ regions at DNS index 4900.
The first UniTurbFlow realization (E1, seed 42) and the mean of eight velocity fields (E8, seeds 42--49) use the same 32\,768 probes.
We compute $Q$ from each velocity field on the $126^3$ interior.
The reference comprises 20\,004 voxels at or above the DNS 99th percentile.
(a) Applying this threshold to both predictions gives E8 fewer hits but also fewer false positives than E1.
(b) Selecting the 20\,004 highest-ranked voxels in each prediction gives E8 more hits.
We classify each voxel in three dimensions before summing along $z$.
Colors show counts on a common cube-root scale.
Numbers below the maps are totals over the full interior.}
\label{fig:objectnew}
\end{figure*}

The voxel counts in Fig.~\ref{fig:objectnew} explain how fixed-threshold IoU could rise as more DNS voxels were missed. At the fixed threshold, E8 had 337 fewer true positives and 1562 fewer false positives than E1. At equal volume, E8 had 1621 more true positives. These counts precede the selection of connected regions.

To assess sensitivity to the choice of realization, we divided the 64 realizations at index 4900 into eight disjoint groups of eight consecutive seeds (42--105). For each group, we computed $Q$ from the mean velocity and compared the resulting object $F_1$ with the average of the eight individual scores. At the 99th percentile of DNS $Q$, averaging reduced $F_1$ in every group, from 0.336 to 0.270 on average. Mean object recall fell from 0.259 to 0.187. To match the volume selected in the DNS, we retained the 20\,004 voxels with the largest $Q$ in each prediction before identifying connected regions. Under this rule, $F_1$ rose in every group, from 0.483 to 0.556 on average. Mean object precision rose from 0.488 to 0.639, while recall increased in six groups. All eight groups shared the same DNS subvolume and probe layout. Averaging the eight $Q$ fields instead of computing $Q$ from the mean velocity gave the same directions of change in group-mean $F_1$, with values of 0.277 at the fixed threshold and 0.550 at equal volume.

We repeated this comparison with archived Step~6 predictions for three previously examined subvolumes from the same DNS (indices 3540, 3660 and 3780). Each subvolume had three layouts of 36\,864 probes. All nine layouts used the same pair of random initial fluctuation fields. We evaluated $Q$ throughout the $126^3$ interior, including probe sites. For each layout, we compared the object scores of the mean velocity with the average of the two individual scores. At equal volume, object $F_1$ increased in all nine layouts, from 0.227 to 0.360 on average. At the fixed 99th percentile of DNS $Q$ in each subvolume, precision increased and recall decreased in every layout. Object $F_1$ rose in five layouts and fell in four, with the mean changing from 0.202 to 0.198. The consistent decline at the fixed threshold in R1 thus did not recur in this comparison.

\paragraph{Fine-scale vorticity within the reference regions}
The full-volume velocity error in shells 49--58 was 1.03951 for E8, compared with 1.05788 for the supervised estimate and 1.02327 for projected RBF. E8 contained twice as much power as projected RBF relative to DNS (0.12164 versus 0.06022). Its cross term with DNS was also larger (0.02053 versus 0.00657), but twice the increase in the cross term was smaller than the increase in power. This accounts for the lower error of projected RBF in Eq.~(\ref{eq:banderror}).

A full-volume spectrum does not specify where the aligned fluctuations occur. We therefore examined the curl in the same band within the 11\,115 voxels belonging to the 109 elongated DNS regions at the fixed threshold. The normalized inner product with DNS was 0.0759 for E8, 0.0476 for the supervised estimate and 0.0465 for projected RBF. The corresponding relative errors were 1.0264, 1.0462 and 1.0133 (Supplementary Table~S4). For all three estimates, setting the band to zero would have given a smaller error. Thus E8 improved the overlap of high-$Q$ voxels on this block while much of the fine-scale vorticity within those regions remained unresolved.

We then restricted the comparison to the 19 DNS regions matched by E8 (seeds 42--49) at index 4900. In this post hoc analysis, we selected the matches once using the DNS 99th percentile of unfiltered $Q$. We retained all 5\,835 voxels in the 19 reference regions, including those outside the predicted matches. Within this fixed set, the pooled normalized inner product between the spectral curls of the centered, Hann-windowed prediction and DNS fell from 0.833 in shells 17--32 to 0.266 in shells 33--48 and 0.077 in shells 49--58.

Counting each region once, E8 gave a smaller relative $L_2$ error than a zero curl field in 19 of 19, 12 of 19 and 1 of 19 regions in the three successive bands. The sole error below one in shells 49--58 was 0.995. Across all 109 reference regions, 25 had errors below one in this band, including 24 of the 90 regions that E8 missed. Selecting regions by their overlap in unfiltered $Q$ therefore changes the population being assessed. Supplementary Fig.~\ref{fig:bandnew} shows one matched region. Supplementary Table~S5 reports the pooled errors and counts.

Reweighting the eight draws offered little scope for reducing the full-volume velocity error. Even when DNS determined a separate real weight per draw in each of the ten shells from 49 to 58, the greatest possible reduction in this band was 3.71--4.22\% across the eight groups. Requiring at least 95\% of each group's mean-field band power reduced this range to 0.42--0.57\% (Supplementary Note~1). These are bounds on the velocity coefficients after windowing. The local curl errors above concern a different quantity.

\subsection{Regional supervision and fine-scale motion}

We tested whether penalizing errors in the spectral curl inside elongated DNS regions improved fine-scale reconstruction. The six time folds applied only to the correction heads. The frozen R1 networks had already seen all twelve blocks. Relative to E8, the regional correction reduced mean full-volume velocity error in shells 49--58 by 1.07\% for seed 7301 and 0.97\% for seed 7302 (Table~\ref{tab:regional}). Both reductions fell short of the prespecified 5\%. Over shells 49--64 the reductions were 0.30\% and 0.23\%, while the error in shells 59--64 increased by 1.97\% and 2.02\%.

\begin{table*}[!tbp]
\caption{\label{tab:regional}Six-fold evaluation of corrections to E8 on the R1 training blocks. Joint and Regional denote $L_{\rm joint}$ and $L_{\rm reg}$, respectively. Both sets of band metrics use shells 49--58. The regional metrics pool the vector components and voxels within each block's reference mask before averaging block scores. Object $F_1$ uses the fixed DNS threshold on unfiltered fields. The correction seeds share the same E8 reference.}
\centering
\small
\setlength{\tabcolsep}{4pt}
\begin{tabular}{llrrrrrrrrr}
\toprule
 & & \multicolumn{4}{c}{Full-volume velocity} & \multicolumn{4}{c}{Spectral curl in $\mathcal R$} & \\
\cmidrule(lr){3-6}\cmidrule(lr){7-10}
Field & Seed & $e$ & $r$ & $c$ & $\rho$ & $e_{\mathcal R}$ & $r_{\mathcal R}$ & $c_{\mathcal R}$ & $\rho_{\mathcal R}$ & Object $F_1$ \\
\midrule
E8       & ---  & 1.1013 & 0.2563 & 0.0202 & 0.0435 & 1.0817 & 0.2157 & 0.0219 & 0.0502 & 0.3251 \\
Joint    & 7301 & 1.0815 & 0.1982 & 0.0133 & 0.0305 & 1.0735 & 0.1928 & 0.0190 & 0.0427 & 0.3688 \\
Regional & 7301 & 1.0894 & 0.2148 & 0.0128 & 0.0286 & 1.0921 & 0.2088 & 0.0062 & 0.0131 & 0.3638 \\
Joint    & 7302 & 1.0803 & 0.1946 & 0.0129 & 0.0293 & 1.0754 & 0.1886 & 0.0147 & 0.0328 & 0.3745 \\
Regional & 7302 & 1.0906 & 0.2137 & 0.0110 & 0.0250 & 1.0834 & 0.2114 & 0.0172 & 0.0381 & 0.3582 \\
\bottomrule
\end{tabular}
\end{table*}

For the regional correction in shells 49--58, a lower mean power ratio $r$ reduced the mean of $e^2$ relative to E8. A decrease in $c$ offset part of this reduction, and $\rho$ also fell. For this correction, the sum of absolute changes in $r$ across blocks divided by the sum of the E8 power ratios was 26.79\% and 27.50\%, exceeding the 5\% limit for both seeds. Both corrections preserved E8 at the probes and the maximum normalized divergence of the velocity increment was $7.11\times10^{-8}$.

To isolate the regional term, we compared each regional head with its counterpart trained on the joint loss alone. Adding the term increased full-volume velocity error in shells 49--58 at all six times for both seeds. The reference masks contained 1067 elongated regions in total. Mean $e_{\mathcal R}$ increased by 1.73\% and 0.74\% for seeds 7301 and 7302, respectively. This error fell at none of the six times for seed 7301 and at only one time for seed 7302. Only seed 7302 improved both $c_{\mathcal R}$ and $\rho_{\mathcal R}$. Both corrections raised fixed-threshold object $F_1$ relative to E8, but the joint loss alone gave the higher score for each seed. The localization gain therefore did not require regional supervision.

\subsection{Interpretation and limitations}
\label{sec:limits}

The drift comparison separates agreement at the probes from localization between them. With the same measurements, background and zero initial fluctuations, enabling the drift improved equal-volume overlap away from the probes on all nine layouts. The fit at the probes deteriorated in every case. A closer fit to the measured velocities therefore cannot explain the gain in overlap. The full-field log-spectrum error also increased on every layout.

Averaging changed both the locations and the number of regions that crossed a fixed threshold. For the conditional model, E8 gave fewer false-positive voxels than E1, but it also missed more reference voxels (Fig.~\ref{fig:objectnew}). Counting individual elongated regions revealed a loss of recall across all eight groups of draws. At equal volume, the prediction could include voxels below the fixed DNS threshold. Under this rule, object $F_1$ increased in every group. Mean precision rose from 0.488 to 0.639, whereas recall rose from 0.479 to 0.492. The gain came mainly from fewer unmatched predictions. The two-draw averages from the earlier model reproduced the equal-volume improvement on all nine layouts. At the fixed threshold their recall also fell on every layout, although the change in $F_1$ varied in sign. The common finding is a trade-off between ranking the strongest regions and detecting regions at the reference intensity.

The definition of $Q$ helps explain why the location of a region can be easier to recover than the motion within it. The scalar $Q$ is half the difference between the squared norms of the rotation and strain tensors. A high value identifies where rotation dominates strain in the full velocity gradient, but it does not specify the direction of vorticity in a given Fourier band. Even within the 19 matched regions, the spectral curl showed little alignment with DNS in shells 49--58. Studies of vortex tubes across scales extract axes after separating the velocity into bands.~\cite{tsuruhashi2022hierarchy} The connected regions examined here describe the geometry of a thresholded field at one instant. They establish neither continuity of a tube axis nor persistence in time.

The evidence is strongest for paired comparisons on the same measurements. The three drift tests vary position and time within one simulation. The later-time R1 comparison used one previously examined subvolume with spatial overlap with two training blocks. Its eight groups quantify variation across draws at fixed observations. Neither those groups nor the nine layouts represent independent simulations. In the six-fold study, the time split applied only to the correction heads. It provides no test of R1 on new flows. The local learning baselines used different training budgets, and the short Gen4Turb run left large errors at the probes. The pressure estimates require boundary data and the noisy tests assume a known noise level. Appendix~\ref{sec:astra_e8_protocol} describes the prespecified protocol for a separate set of subvolumes.

\section{Conclusions}
\label{sec:conclusions}

Sparse three-component measurements supported more accurate localization of the highest-ranked $Q$ regions when the learned drift was enabled. Averaging velocities also improved the matching of elongated regions when the selected volume was held fixed. At a common physical threshold, averaging reduced region recall, and the fine-scale curl inside the reference regions remained weakly aligned with DNS on the conditional test block. These results distinguish the ability to locate strong rotation relative to strain from the ability to reconstruct the motion within it. In the six-fold development study, explicitly penalizing regional curl errors increased their mean relative to the joint loss alone for both training seeds.

\begin{acknowledgments}
The author acknowledges the Johns Hopkins Turbulence Databases (JHTDB) and SciServer platform for public access to direct numerical simulation datasets.
\end{acknowledgments}

\section*{Data Availability Statement}
All DNS velocity and pressure fields used in this study are publicly accessible from the Johns Hopkins Turbulence Databases (\url{https://turbulence.pha.jhu.edu}). Source code, trained checkpoints, and evaluation scripts for \textsc{UniTurbFlow} will be released upon publication.

\section*{Author Declarations}
\subsection*{Conflict of Interest}
The author has no conflicts to disclose.

\appendix
\section{Prospective test of a correction to the eight-member mean}
\label{sec:astra_e8_protocol}

This appendix records the protocol fixed before evaluation. Here E8 denotes the mean of eight conditional velocity fields on each probe layout. We will compare E8 and its corrected velocity field against DNS in shells 49--58, subject to a limit on the change in band power relative to E8. This band excludes the shells closest to the cutoff. We will report shells 49--64 separately.

\paragraph{Data and prediction.}
We will freeze both R1 networks at their final exponentially averaged weights and train only the correction on the 12 native-grid training blocks, with one mask per block. The primary test will use six additional $128^3$ blocks of \texttt{isotropic1024coarse} at indices 3580, 3820, 4080, 4330, 4580 and 4880. A separate transfer test will use one native-grid block from each of three \texttt{isotropic8192} snapshots (zero-based indices 1--3, retrieval identifiers 2--4). A given shell index corresponds to eight times the physical wavenumber on the finer grid.

Each test block will have two random masks, each with 32\,768 distinct noiseless three-component probes. For every layout we will use the same eight seeds (42--49) and 16-step bridge sampler as in R1. We will average velocity before computing $Q$. We will save and seal all predictions before scoring against the test DNS, average scores over masks within each block and weight blocks equally within each dataset. We will keep datasets and training seeds separate.

\paragraph{Matched corrections.}
The 16 inputs are E8 centered on the probe mean, the componentwise sample standard deviation, the supervised estimate minus E8, the probe residual multiplied by eight and zero elsewhere, the mask and the grid curl of E8. We will set the curl channels to zero on the outer faces. We will divide all vector inputs by $s_{\rm obs}=\max(\sigma_{\by},10^{-6})$, computed after subtracting the measured component means. The bridge scale $s$ in Sec.~\ref{sec:bridge} uses residuals from the fitted background. Four $3^3$ convolutional layers with 24 channels, dilations $(1,2,3,1)$, group normalization and SiLU activations will feed a zero-initialized $1^3$ convolution predicting $\bA_\theta$. The correction will be
\begin{equation}
 \delta\bu = \nabla_{\rm grid}\times
 [0.08s_{\rm obs}\,m\,\tanh(\bA_\theta)] .
\end{equation}
We will use centered differences in grid units and set $m=0$ on the outer faces, at probes and at their six axial neighbors, with $m=1$ elsewhere. Adding this curl to E8 preserves its probe values, including any residual error.

For each seed (7301 and 7302), two networks will share their initialization and block order. We will use the last weights after 1536 AdamW updates. The control loss $L_v$ is velocity mean squared error divided by the E8 value on the same block. For bands $j=1,2,3$ covering shells 33--48, 49--58 and 49--64, we define
\begin{align}
 L_{\rm joint} &= L_v + \sum_{j=1}^3 \alpha_j e_j^2 + 0.4 L_P + 0.5 L_Q,\\
 L_P &= \sum_{j=1}^3 (r_j/r_j^{\rm E8}-1)^2 .
\end{align}
Here $\alpha=(0.5,1.5,0.5)$ and Eq.~(\ref{eq:banderror}) gives the complex Fourier error and power ratio. We will divide both $Q$ fields by the training DNS 99th percentile and average the smooth $L_1$ loss with transition at 0.2 over the interior, weighting DNS-positive nodes by 21 and all others by one. This comparison tests the three added terms jointly.

\paragraph{Spatial tests.}
We will use $Q\geq q_*$ in both fields at the DNS 99th percentile $q_*$. Equal-volume IoU will match the exact number of DNS-positive nodes. At the fixed DNS threshold we will identify 26-connected components containing at least 16 nodes and exclude those touching the boundary of the $126^3$ interior. For the two largest coordinate covariance eigenvalues in grid units we require $\lambda_1\geq4\max(\lambda_2,1/12)$. We will maximize the number of one-to-one matches with IoU at least 0.1, breaking ties by total IoU. Object $F_1$ is twice the match count divided by the combined object count.

\paragraph{Decision criteria.}
For each seed, the joint correction must reduce mean $e_2$ by at least 5\% relative to E8 and beat the matched velocity control. It must improve on E8 in at least five of six primary blocks or all three transfer blocks, respectively. Both $c_2$ and $\rho_2$ must rise and the relative error in the spectral curl of the windowed velocity must fall in this band. Neither $e_1$ nor $e_3$ may increase. For each band the sum of $|r_j-r_j^{\rm E8}|$ over layouts must be at most 5\% of the sum of $r_j^{\rm E8}$. Off-probe RMSE may rise by at most 2\% and neither IoU nor AP may fall by more than 0.002. Object $F_1$ must exceed both E8 and the velocity control, with reference objects in every layout. Both corrections must preserve every E8 probe value exactly and satisfy $h\|\nabla_h\cdot\delta\bu\|_\infty/\|\bu_{\rm E8}\|_\infty\leq10^{-6}$ on every layout.

As an additional check on location, we will take the spectral curl of the centered, Hann-windowed velocity over the full block, retain shells 49--58 and inverse transform. We will then restrict each field to the same elongated DNS components, including unmatched ones. Relative to E8, the mean local relative $L_2$ error must decrease and the mean normalized real inner product must increase, with equal weight per layout. Empty regions or zero local norms preclude support. This diagnostic measures agreement within DNS regions without assigning vortex identities. Each dataset will require both seeds to pass all criteria, including the local and physical checks.

\bibliography{references}

\onecolumngrid
\clearpage
\section*{Supplementary material}
\noindent\includegraphics[width=\textwidth]{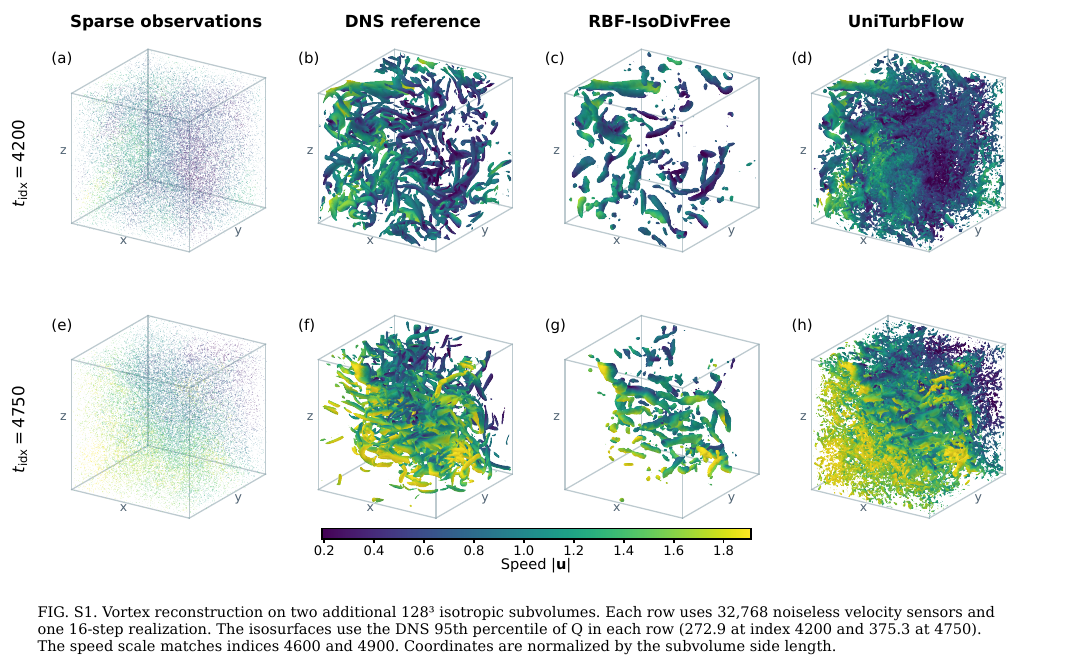}\par

\noindent\textbf{Table S1.} Velocity RMSE for the 46 observation settings in the sampling-density, sensor-layout, noise and transfer tests (\texttt{table\_s1.csv}). For Step~6, \texttt{single} and \texttt{mean8} in the column names denote E1 and E8.\par\smallskip
\noindent\textbf{Table S2.} Voxel overlap, velocity RMSE and log-spectral error for each of the eight sensor layouts, with regional matches at the DNS 95th percentile and equal-volume overlap at the 99th percentile (\texttt{table\_s2.csv}).\par\smallskip
\noindent\textbf{Table S3.} Interior pressure recovery with common DNS pressure on all six faces. The three sources are zero, gradients of the ensemble-mean velocity and gradients of the DNS velocity (\texttt{table\_s3.csv}).\par\smallskip
\noindent\textbf{Table S4.} Full scores for Table~\ref{tab:matchednew} (\texttt{table\_s4.csv}). Columns \texttt{on} and \texttt{off} give velocity RMSE at probes and elsewhere. Prefixes \texttt{hi} and \texttt{tail} denote shells 49--58 and 49--64. For UniTurbFlow, \texttt{seed42} and \texttt{mean8} denote E1 and E8. For Gen4Turb-local, the corresponding rows are \texttt{gen4turb42} and \texttt{gen4turb8}.\par\smallskip
\noindent\textbf{Table S5.} Spectral curl inside elongated DNS regions at index 4900 (\texttt{table\_s5.csv}). Matched and unmatched subsets are defined separately for each prediction at the fixed threshold. All rows use layout 42. The group \texttt{mean8} uses seeds 42--49. Each subsequent group of eight is labeled by its first seed.\par\smallskip
\noindent\textbf{Table S6.} Bounds on the full-volume velocity error for each of the eight seed groups in Supplementary Note~1 (\texttt{table\_s6.csv}).\par\smallskip
\noindent\textbf{Table S7.} Curl error and normalized inner product in each of the 109 DNS regions for UniTurbFlow E8 (seeds 42--49) (\texttt{table\_s7.csv}). S denotes the spectral curl of windowed velocity. D and W denote centered differences after and before windowing, respectively. The match indicator uses unfiltered $Q$.

\clearpage
\setcounter{figure}{1}
\renewcommand{\thefigure}{S\arabic{figure}}
\renewcommand{\theHfigure}{supp.\arabic{figure}}
\begin{figure}[!htbp]
\centering
\includegraphics[width=\textwidth,height=.815\textheight,keepaspectratio]{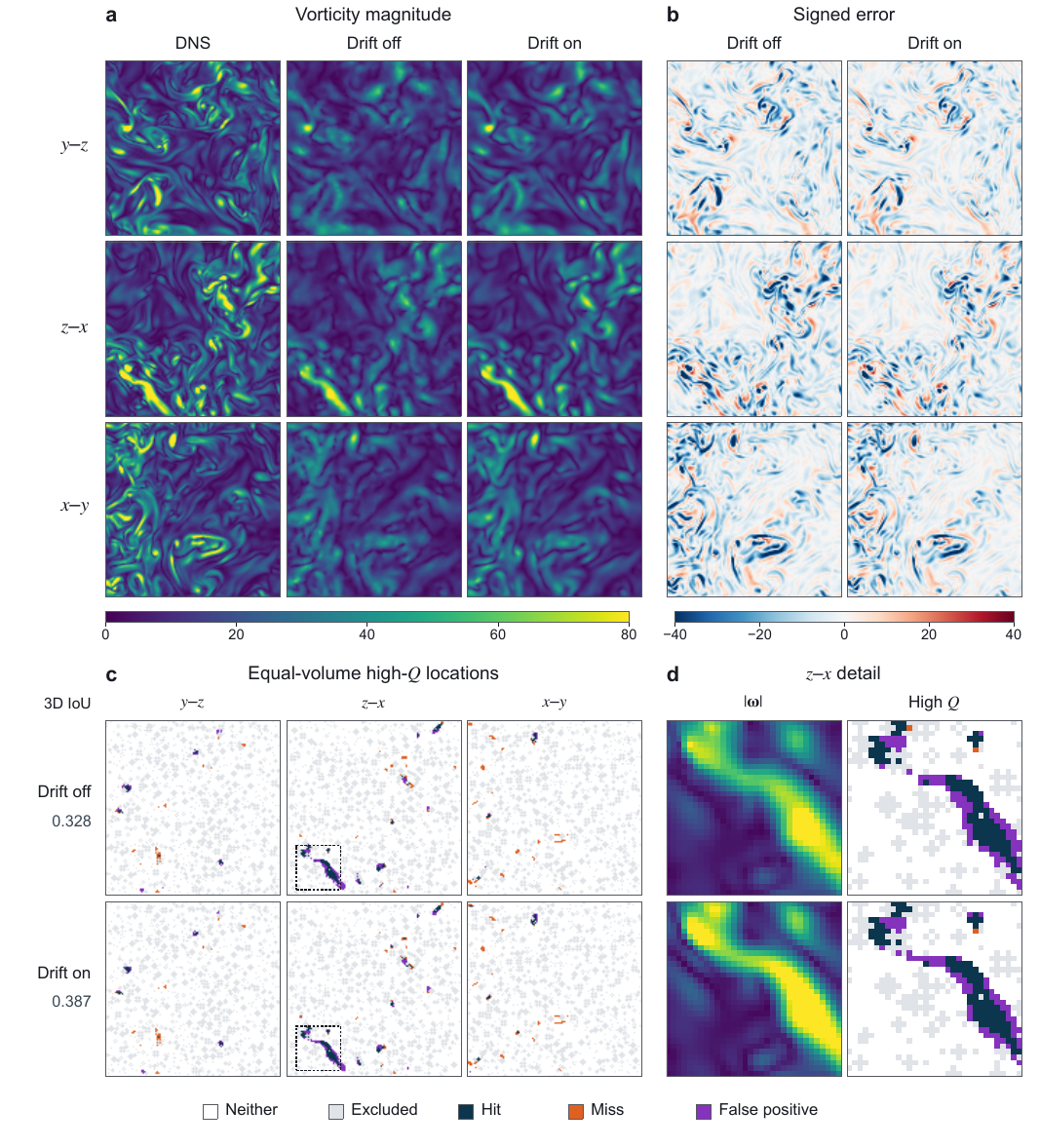}
\caption{\textbf{Effect of the learned drift at zero initial fluctuation.}
Only the drift changes between reconstructions of the same $128^3$ block (DNS index 3540, layout 1251, 36\,864 probes).
\textbf{a}, Vorticity magnitude on three central planes (zero-based index 64).
\textbf{b}, Reconstructed minus DNS magnitude (blue to red, $-40$ to $40$).
\textbf{c}, The DNS reference comprises the 15\,901 nodes above the 99th percentile of $Q$ among 1\,590\,101 eligible nodes. Each estimate contributes its 15\,901 highest-ranked nodes. Selection and IoU use the full volume before slicing. Navy marks hits, orange misses, purple false positives and gray excluded nodes.
\textbf{d}, The boxed $32\times32$ window maximizes the DNS high-$Q$ count across the three planes, with ties resolved by plane and then grid order. Magnitudes in \textbf{a} and \textbf{d} share a scale from 0 to 80.}
\label{fig:driftnew}
\end{figure}
\clearpage
\begin{figure}[!htbp]
\centering
\includegraphics[width=\textwidth,height=.815\textheight,keepaspectratio]{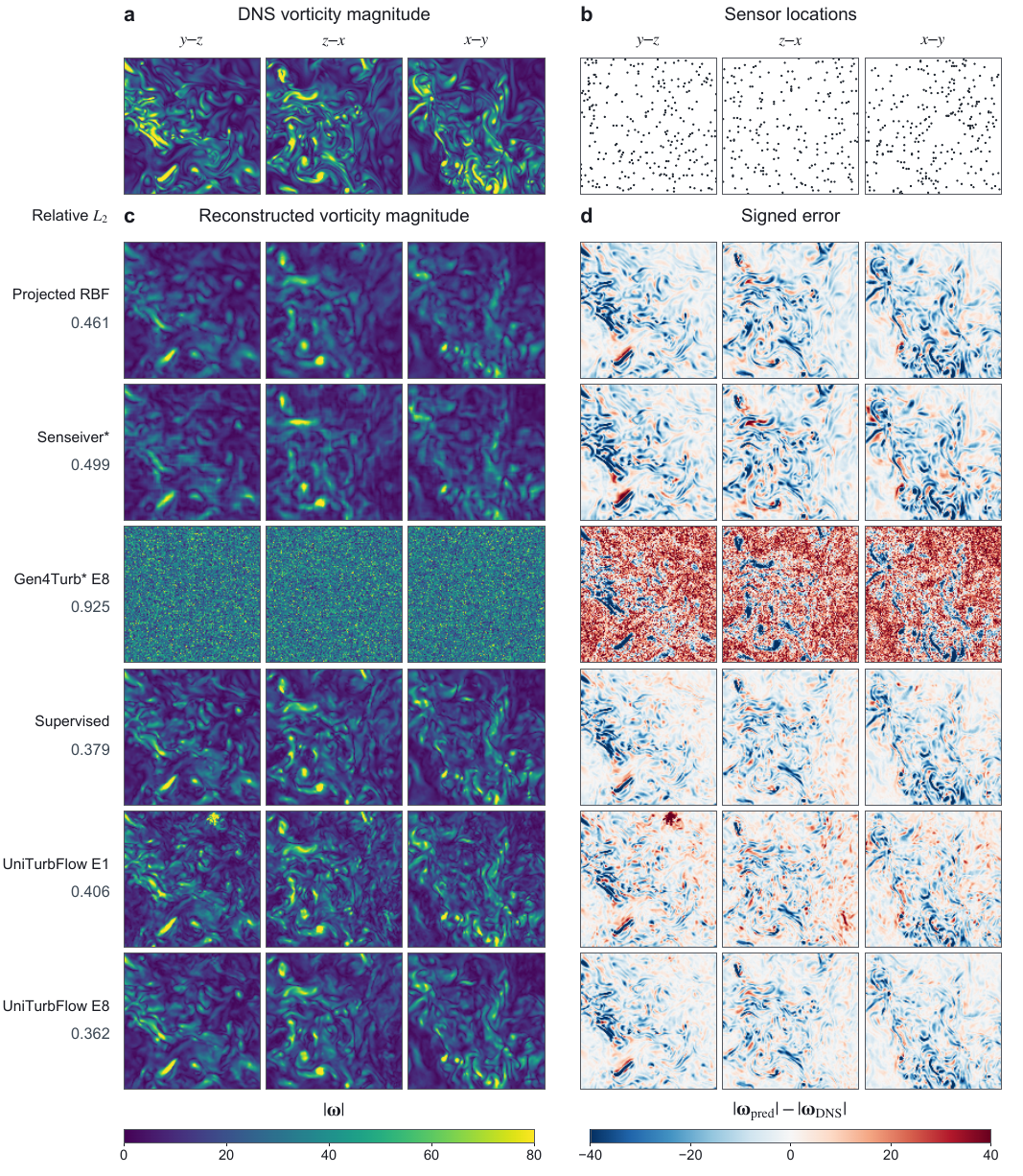}
\caption{\textbf{Vorticity reconstructed from sparse velocity measurements.}
\textbf{a}, DNS vorticity magnitude on three central planes of a $128^3$ block (DNS index 4900, zero-based plane index 64).
\textbf{b}, In-plane locations from the common set of 32\,768 noiseless three-component probes.
\textbf{c}, Reconstructed magnitudes on the DNS scale (0 to 80). Relative $L_2$ errors use the $126^3$ interior for centered differences. Asterisks mark local adaptations. E1 denotes the first UniTurbFlow realization (seed 42). For each model labeled E8, we average eight velocity fields before taking the curl.
\textbf{d}, Reconstructed minus DNS magnitude (blue to red, $-40$ to $40$). Display limits do not affect errors.}
\label{fig:orthonew}
\end{figure}
\clearpage
\noindent\textbf{Supplementary Note 1.} \textbf{Limits of linear recombination within Fourier shells.}
For each of eight disjoint groups of eight draws at index 4900, we used DNS to bound the reduction in full-volume velocity error attainable by reweighting the draws in shells 49--58. We accumulated each group mean in seed order in single precision. We centered and Hann-windowed each field. In each shell we allowed eight unrestricted real weights, one per draw, shared by all modes and velocity components. Let $P$ project orthogonally onto the direct sum of these shellwise spans under the real part of the complex inner product. For the DNS band vector $y$, set $a=\|Py\|_2/\|y\|_2$. Any candidate $x$ in this space with $s=\|x\|_2/\|y\|_2$ satisfies
\[
\frac{\|x-y\|_2^2}{\|y\|_2^2}
\geq 1+s^2-2as,
\]
since $\mathrm{Re}\langle x,y\rangle=\mathrm{Re}\langle x,Py\rangle\leq\|x\|_2\|Py\|_2$. Equality holds along $Py$. The minimum relative error is $\sqrt{1-a^2}$. To retain at least 95\% of the group mean's total band power, the minimizing norm ratio becomes $s=\max(a,\sqrt{0.95r_0})$, where $r_0$ is that mean's band power divided by DNS band power. Table~S6 also gives the analogous calculation for one real weight per shell on the group mean.

Relative to each group mean, the largest reduction in $e$ with eight weights per shell ranged from 3.71\% to 4.22\% without the power constraint and from 0.42\% to 0.57\% with it. These bounds concern continuous real weights applied to the stored members on one layout. They do not constrain weights that vary within a shell or nonlinear corrections.

\medskip
\noindent\textbf{Error bounds for each group of eight draws.}
For the first group, a 5\% reduction in error would require $e\leq0.98754$. At the measured power ratio $r_0=0.12164$, Eq.~(\ref{eq:banderror}) would then require
$\rho\geq(1+r_0-0.98754^2)/(2\sqrt{r_0})\simeq0.210$.
The largest normalized inner product in this group is $a=0.06565$, even with the reference available to select all 80 weights.

\begin{center}
\begin{tabular}{@{}lrrrrrr@{}}
\toprule
 & \multicolumn{3}{c}{Mean velocity} & \multicolumn{3}{c}{Weights fitted to DNS}\\
\cmidrule(lr){2-4}\cmidrule(lr){5-7}
Seeds & $r_0$ & $\rho$ & $e$ & $a$ & Minimum $e$ & Minimum $e$ at $r\geq0.95r_0$\\
\midrule
42--49 & 0.12164 & 0.05885 & 1.03951 & 0.06565 & 0.99784 & 1.03486 \\
50--57 & 0.12599 & 0.05728 & 1.04179 & 0.06602 & 0.99782 & 1.03634 \\
58--65 & 0.12467 & 0.06412 & 1.03893 & 0.07305 & 0.99733 & 1.03352 \\
66--73 & 0.11561 & 0.05899 & 1.03706 & 0.06784 & 0.99770 & 1.03193 \\
74--81 & 0.11664 & 0.05744 & 1.03798 & 0.06377 & 0.99796 & 1.03361 \\
82--89 & 0.11897 & 0.05691 & 1.03909 & 0.06767 & 0.99771 & 1.03321 \\
90--97 & 0.12741 & 0.06005 & 1.04141 & 0.06771 & 0.99771 & 1.03630 \\
98--105 & 0.11852 & 0.06684 & 1.03562 & 0.07446 & 0.99722 & 1.03084 \\
\bottomrule
\end{tabular}
\end{center}
\noindent All groups use one subvolume and the same observations. The calculation deliberately relaxes measurement and divergence constraints. The lower bound is on the full-volume velocity error after windowing. It gives no bound on errors restricted to individual connected regions.

\begin{figure}[!htbp]
\centering
\includegraphics[width=.94\textwidth,height=.79\textheight,keepaspectratio]{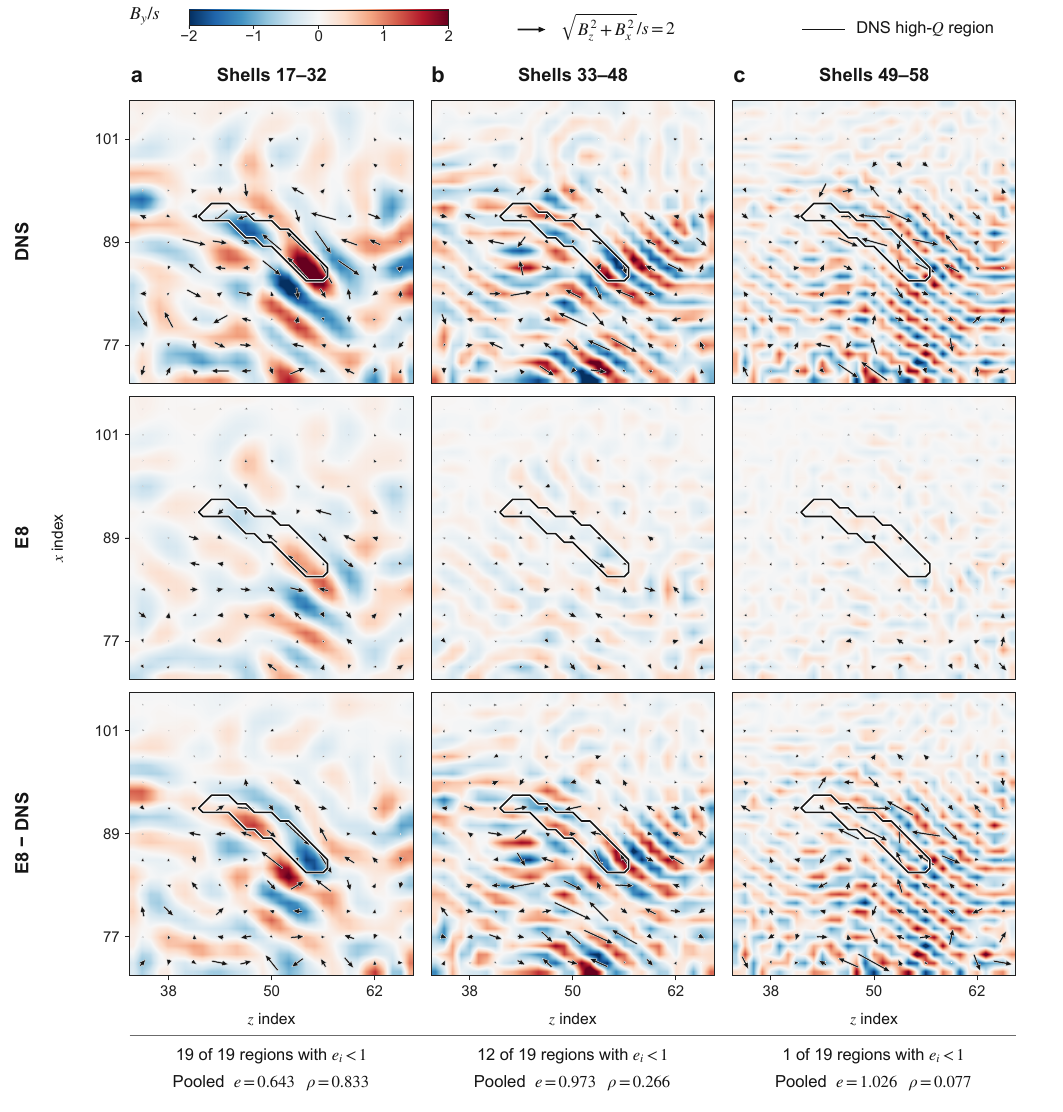}
\caption{\textbf{Spectral curl in matched high-$Q$ regions.}
For the $128^3$ R1 cutout at index 4900, E8 averages eight velocities (seeds 42--49) conditioned on the same $1/64$ sensor layout.
We matched 19 of 109 elongated DNS regions at the common DNS $Q_{99}$ threshold.
Before viewing the band maps, we selected the match with the most DNS voxels in the central $64^3$ cube and its largest Cartesian section there ($y=73$, zero-based).
The black contour marks this DNS section throughout.
For each band, $\mathbf{B}$ is the spectral curl of the centered, Hann-windowed velocity, computed on the full cube.
Each column uses its own DNS vector RMS $s$ over the displayed $33\times33$ patch. Color shows $B_y/s$ clipped at $\pm2$, and arrows show $(B_z,B_x)/s$. The bottom row shows E8 minus DNS. Compare amplitudes within a column.
Below each column, $e_i<1$ counts complete three-dimensional reference regions where E8 outperformed a zero curl estimate in that band.
The relative $L_2$ error $e$ and normalized inner product $\rho$ pool all 5,835 voxels in the 19 regions. For the region illustrated, $e_i=1.045$ in shells 49--58.}
\label{fig:bandnew}
\end{figure}

\medskip
\noindent\textbf{Supplementary Note 2. Dependence on the reference region.}
For the first group, we divided the 109 elongated DNS regions into matched and unmatched sets using the fixed threshold on the full field. Each entry below gives the relative curl error pooled over the indicated voxels, followed in parentheses by the number of individual regions with error below one. The denominator is the number of regions in that row. The displayed region in Fig.~\ref{fig:bandnew} illustrates the matched subset. No shellwise fitting enters these values.
\begin{center}
\begin{tabular}{@{}lrrrrr@{}}
\toprule
DNS subset & Regions & Voxels & Shells 17--32 & Shells 33--48 & Shells 49--58\\
\midrule
All & 109 & 11115 & 0.662 (108) & 0.966 (75) & 1.026 (25) \\
Matched & 19 & 5835 & 0.643 (19) & 0.973 (12) & 1.026 (1) \\
Unmatched & 90 & 5280 & 0.684 (89) & 0.959 (63) & 1.027 (24) \\
\bottomrule
\end{tabular}
\end{center}
\noindent These counts weight regions equally. The pooled errors weight each squared relative error by that region's share of reference curl power before taking the square root. A match depends on the full-field $Q$ mask, whereas these errors describe fluctuations within a specified band.

\medskip
\noindent\textbf{Sensitivity to the curl operator.}
We replaced spectral differentiation by centered differences taken after or before multiplication by the Hann window. We selected the shells after both operations and applied the same procedure to DNS and E8. The counts among matches remained 19, 12 and 1 across the three bands. In shells 49--58 the single region below unit error changed from region 71 (spectral, $e_i=0.995$) to region 80 (both difference calculations, $e_i=0.993$). Across all 109 regions the count fell from 25 to 22 for either difference calculation (Table~S7).

\clearpage
\clearpage
\end{document}